%% file: main.tex
\documentclass[sigplan,nonacm]{acmart}

\usepackage{graphicx}
\usepackage{fontawesome}
\usepackage{quantikz}
\usepackage{algorithm}
\usepackage[noend]{algpseudocode}
\usepackage{float}
\usepackage{xspace}
\usepackage{booktabs}
\usepackage{pgfplots}
\pgfplotsset{compat=1.18}
\usepackage{tcolorbox}

\usepackage{xcolor}

\newtcolorbox{takeaway}{
  colback=black!5,
  colframe=black!5,
  boxrule=0pt,
  arc=2pt,
  left=6pt, right=6pt, top=4pt, bottom=4pt,
  before upper={\textbf{Summary.}\hspace{0.5em}\ignorespaces},
}

\hypersetup{hypertexnames=false}
\usepackage[capitalise,nameinlink]{cleveref}
\crefname{algorithm}{Alg.\@}{Algs.\@}
\Crefname{algorithm}{Alg.\@}{Algs.\@}
\crefname{appendix}{Appendix}{Appendices}
\Crefname{appendix}{Appendix}{Appendices}
\crefname{figure}{Fig.\@}{Figs.\@}
\Crefname{figure}{Fig.\@}{Figs.\@}
\crefname{section}{Sec.\@}{Secs.\@}
\Crefname{section}{Sec.\@}{Secs.\@}
\crefname{table}{Tab.\@}{Tabs.\@}
\Crefname{table}{Tab.\@}{Tabs.\@}

\usepackage{etoolbox}
\usepackage{enumitem}
\newlist{researchquestions}{enumerate}{1}
\setlist[researchquestions]{label=\textbf{RQ\arabic*.}, ref=\arabic*,
                            leftmargin=*, itemsep=2pt, topsep=4pt}
\AtBeginEnvironment{lemma}{\crefalias{theorem}{lemma}}
\AtBeginEnvironment{definition}{\crefalias{theorem}{definition}}
\AtBeginEnvironment{example}{\crefalias{theorem}{example}}
\crefname{lemma}{Lemma}{Lemmas}
\Crefname{lemma}{Lemma}{Lemmas}
\crefname{definition}{Definition}{Definitions}
\Crefname{definition}{Definition}{Definitions}
\crefname{example}{Example}{Examples}
\Crefname{example}{Example}{Examples}

\newcommand{\murm}{\textsc{murm}}
\newcommand{\tool}{\textsc{tzap}\xspace}
\newcommand{\canon}{\operatorname{canon}}
\newcommand{\circs}{\mathsf{Circ}}
\newcommand{\Frontier}{\mathsf{Frontier}}
\newcommand{\sem}[1]{U_{#1}}

\usetikzlibrary{positioning,arrows.meta}

\colorlet{murmcolor}{black}
\tikzset{
    murm circuit/.style={
        arrows/.append style={draw=murmcolor, line width=0.7pt},
        internal/.append style={draw=murmcolor, line width=0.7pt}
    },
    murm gate/.style={
        draw=murmcolor,
        fill=white,
        text=murmcolor,
        line width=0.7pt,
        rounded corners=0pt
    },
    murm window/.style={
        fill=yellow!10,
        inner xsep=0pt,
        rounded corners
    },
    murm control/.style={draw=murmcolor, fill=murmcolor},
    murm target/.style={draw=murmcolor, line width=0.7pt}
}

\begin{document}

\title{Fast Quantum-Circuit Superoptimization}

\author{Aws Albarghouthi}
\affiliation{%
  \institution{University of Wisconsin--Madison}%
  \country{~\\}%
}

\begin{abstract}
Optimizing quantum circuits is critical: circuits must fit within the resource
limits of a quantum computer, and every unnecessary operation increases their
cost and probability of failure.
We present a simple optimization algorithm for quantum circuits that (1) is very
fast, (2) scales to millions of operations, and (3) matches or outperforms the
optimization quality of the best existing optimizers \emph{and} superoptimizers.

Our key insight is that we can compactly represent circuit equivalence classes as a map which associates a \emph{projective unitary} with a smallest representative circuit implementing it. We give a sound algorithm for synthesizing such maps, which we call \emph{minimal unitary representative maps}
(\murm{}). Armed with a \murm{}, our optimizer inspects every bounded subcircuit in a linear
pass and replaces it with a minimal variant.
Incremental computation and symbolic arithmetic make every replacement fast and sound.
Our evaluation shows that our approach achieves significantly greater circuit reductions than leading optimizers, runs orders of magnitude faster, and scales to circuits with millions of operations.
~\\~\\
\noindent
\faGithub\ \ \ \ \url{https://github.com/qqq-wisc/tzap}
\end{abstract}

\maketitle

\section{Introduction}
\label{sec:introduction}
\input{intro}

\section{Overview and Motivation}
\label{sec:background}
\input{background}

\subsection{Optimizing with a \murm{}}
\label{sec:linear-pass-overview}
\input{linear-pass}

\section{Synthesizing \murm{}s}
\label{sec:murm-synthesis}
\input{murm-synthesis}

\section{Linear-Scan Optimization}
\label{sec:linear-pass}
\input{algorithm}

\section{Implementation and Evaluation}
\label{sec:implementation-evaluation}
\input{evaluation}

\section{Related Work}
\label{sec:related-work}
\input{relatedwork}

\section{Conclusion}
\label{sec:conclusion}
\input{conclusion}

\section*{Acknowledgments}
I am grateful for the discussions I've had with Abtin Molavi, Amanda Xu,
Swamit Tannu, and Eugene Lin about this work.

\bibliographystyle{ACM-Reference-Format}
\bibliography{references}

\appendix

\crefalias{section}{appendix}

\section{Full Algorithm}
\label{app:full-algorithm}
\input{appendix}

\section{Cyclotomic Ring}
\label{app:cyclotomic}
\input{appendix-cyclotomic}

\section{\murm{} Synthesis for Another Gate Set}
\label{app:basis}
\input{rq1-figure-ibm}

\input{appendix-basis}

\section{Sizes of Rewrites}
\label{app:rewrite-sizes}
\input{appendix-rewrites}

\section{What a Larger \murm{} Buys}
\label{app:osuper}
\input{appendix-osuper}

\section{Sweeping the \murm{}'s Bounds}
\label{app:sweep}
\input{appendix-sweep}

\section{The Benchmark Suite}
\label{app:benchmarks}
\input{appendix-benchmarks}

\section{Speedup against Circuit Size}
\label{app:speedup-size}
\input{appendix-speedup-size}

\section{Quasar's Benchmarks}
\label{app:quasar}
\input{quasar-figures}

\input{appendix-quasar}

\section{How Each Tool Was Configured}
\label{app:configs}
\input{appendix-configs}

\end{document}

%% file: intro.tex
\input{headline-figure}

A critical layer in the quantum computing stack is the quantum circuit optimizer. The quantum circuit optimizer attempts to reduce the size of a quantum circuit so that it fits within the limits of a target quantum device, runs within a reasonable time, and has a low error probability.

Most existing optimization techniques target the comparatively small circuits that run on
today's machines. The next frontier, \emph{fault-tolerant quantum computing},
brings a different scale. Important workloads, including simulations of
quantum chemistry~\cite{lloyd1996universal,babbush2026grand} and Shor's
algorithm~\cite{shor1994algorithms}, are expected to require millions or even
billions of quantum operations~\cite{babbush2026grand}. An optimizer for these
\emph{megaquop-scale} circuits must process enormous inputs quickly. Existing techniques fall short in scalability,
optimization quality, or both.

Broadly speaking, existing approaches fall into two classes. \emph{Traditional
optimizers} follow the classical compiler playbook: they schedule passes for
gate cancellation, rotation merging, and similar
transformations~\cite{amy2014polynomial,nam2018automated,hietala2021verified,amy2025linear,kissinger2020pyzx}.
These passes apply quickly. Their fixed transformations and orderings
restrict the search, favoring speed over optimization quality. 

\emph{Superoptimizers}, on the other hand, search a vast space of equivalent circuits for the
smallest circuit reachable within a time
budget~\cite{xu2023synthesizing,xu2022quartz,younis2022bqskit,xu2025optimizing,yang2026quasar}.
They can achieve impressive reductions in gate count, often surpassing traditional optimizers. The search is expensive
and scales poorly: optimization can take hours even on circuits that are tiny
compared with projected fault-tolerant workloads~\cite{younis2022bqskit,xu2025optimizing,yang2026quasar}.

\input{intro-figure}

We ask whether we can solve the following \emph{trilemma}:
\begin{center}
    \emph{Can we build a quantum-circuit optimizer that is very fast, scales
    linearly to megaquop circuits, and matches the optimization quality of
    superoptimizers?}
\end{center}
We answer this question affirmatively. We present a radically simple
optimization algorithm that is orders of magnitude faster than existing optimizers, scales to very large circuits in seconds, and matches or improves the gate-count reductions of the best existing optimizers!

\paragraph{Semantic rewriting} We build upon the rewrite-rule view of optimization. A
traditional optimizer carries a few dozen rules written by hand, each
matching one syntactic pattern: $HH\to\varepsilon$, $TT\to S$, and so on. Such
rules are cheap to apply, but they can be myopic. Two subcircuits can do exactly the
same thing and still need separate rules, because they differ in gate order,
gate choice, or qubit layout, and the number of such variants explodes.
Superoptimizers for quantum circuits tend to operate with a large rule set and
perform an expensive search through the space of rule orderings at compile
time~\cite{xu2023synthesizing,xu2022quartz,li2024quarl,yang2026quasar}.

Our observation is that rewrite rules are a myopic and inefficient mechanism for
representing optimizations. A rule is a statement about syntax, while the
optimization it encodes is a statement about semantics: one circuit does the same
thing as another, and the other one is smaller. 
Instead, 
inspired by work in the classical superoptimization literature~\cite{bansal2006automatic} and circuit synthesis from the early aughts~\cite{shende2003synthesis,prasad2006data},
we represent the optimizations \emph{semantically}. 
Specifically, we compactly construct equivalence classes of circuits and associate a minimal representative circuit with each class.

We represent equivalence classes using a map that sends a unitary to the smallest
circuit implementing it. We call it a \emph{minimal unitary representative map}
(\murm{}), and we give an algorithm that efficiently synthesizes one.
A \murm{} is a remarkably compact way of expressing an enormous number of
rewrites. The map our optimizer uses by default holds hundreds of thousands of
entries. Each entry stands for a semantic transformation that a conventional optimizer would need
\emph{many} handwritten rules for. This practically enables very large one-shot rewrites---%
e.g., \cref{fig:large-semantic-rewrite} shows a 25-gate subcircuit, found in a linear-algebra circuit, that a single \murm{}
lookup collapses to five gates in one shot.

We synthesize a \murm{} by enumerating circuits breadth-first, one gate-count layer
at a time. The empty circuit is considered first, followed by all one-gate
circuits, all two-gate circuits, and so on. The first circuit to reach a unitary
is inserted into the map; because enumeration is ordered by length, that first
circuit is a smallest representative of its equivalence class.

Exact unitary matching is critical because the optimizer may perform an
enormous number of replacements. With floating-point matrices, equivalent
circuits may compare unequal, and tolerance-based comparisons may admit small
semantic errors that accumulate across a large circuit. We work with Clifford+$T$
circuits, which allows us to represent every matrix in exact symbolic arithmetic and canonicalize
it to identify matrices that differ only by a global phase.

\paragraph{A linear optimization pass} Armed with a \murm{}, optimizing a circuit amounts to inspecting its subcircuits up to fixed gate and qubit
bounds. Our algorithm does so greedily, in one forward pass through the circuit. 
For every subcircuit encountered, the algorithm computes its exact unitary, queries the
\murm{}, and replaces the subcircuit whenever the \murm{} contains a smaller
representative.

Enumerating subcircuits and querying the \murm{} can be slow, since a naive
implementation builds every subcircuit, and every subcircuit's unitary, from
scratch. We avoid this by working incrementally. Consecutive subcircuits usually
differ by a single gate, so we extend a subcircuit by appending that gate and
updating its unitary in place, rather than rebuilding either. 
With fixed gate and qubit bounds, the number of subcircuits is linearly bounded by the size of the input circuit, giving us a fast and scalable algorithm.

\paragraph{Evaluation} 
We implemented the algorithm as part of the \tool optimizer and evaluated it against leading traditional and search-based optimizers
(\emph{superoptimizers}) on standard benchmarks and megaquop-scale workloads. Our approach can significantly exceed their circuit reductions (total gate count, two-qubit-gate count, and T-gate count) and runs orders of magnitude faster.

\Cref{fig:headline} shows results for a 
$143{,}000$-gate Hamiltonian simulation circuit.
Every optimizer is given three hours. 
Our approach
removes $89\%$ of its gates in \emph{a third of a second}. The best competing
reduction is $43\%$, and it costs $36$ minutes---nearly four orders of magnitude
more time for half the reduction.

We additionally formalize our approach in Lean~\cite{moura2021lean4} and prove its correctness, establishing that the optimized circuit is equivalent to the input circuit.

\paragraph{Contributions} We make the following contributions:
\begin{itemize}
    \item The \emph{minimal unitary representative map}, which associates
    a unitary with a minimal circuit realization.
    \item A sound and efficient \murm{} synthesis algorithm based on exact symbolic
    arithmetic.
    \item A fast linear-scan optimization algorithm that enumerates
     subcircuits and replaces them via \murm{}
    lookup.
    \item Machine-checked soundness proofs in Lean covering \murm{} minimality and
    the semantics preservation of the linear-scan optimization algorithm.
    \item A thorough evaluation of our implementation against
    state-of-the-art traditional optimizers and superoptimizers, including on
    megaquop-scale circuits.
\end{itemize}

%% file: headline-figure.tex
\begin{figure}[t]
    \centering
    \includegraphics[width=\columnwidth]{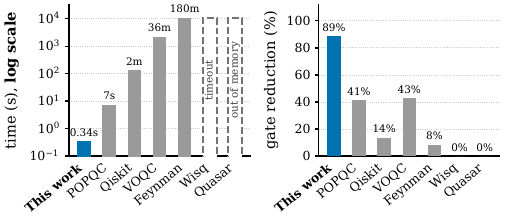}
    \caption{%
        A $143{,}000$-gate Hamiltonian simulation circuit; three hours per tool.
        This work cuts gates by $89\%$ in $0.34$\,s---$2\times$ the reduction of the best
        competitor; orders of magnitude faster.%
    }
    \Description{Two bar charts comparing six optimizers on one circuit:
    runtime on a logarithmic scale, and percentage gate reduction. \tool is
    fastest and reduces the most; two tools fail to produce output.}
    \label{fig:headline}
\end{figure}

%% file: intro-figure.tex
\begin{figure*}[t]
    \centering
    \includegraphics[width=\textwidth]{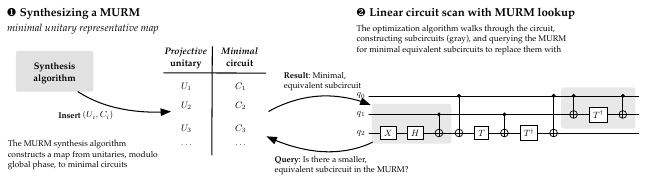}
    \par\vspace{2pt}\rule{\textwidth}{0.4pt}
    \caption{Overview of our quantum-circuit optimization approach}
    \Description{Two-panel overview. The left panel shows synthesis filling a
    table that maps projective unitaries to minimal circuits. The right panel
    shows a linear scan constructing subcircuits and querying the table for a
    smaller equivalent circuit.}
    \label{fig:overview}
\end{figure*}

%% file: background.tex
Imagine that we had an oracle that, given a unitary, returned its smallest
circuit representative. To optimize a circuit, we could look at its
subcircuits, compute the unitary of each one, and query the oracle. Whenever it
returns a smaller circuit, we make the replacement. Circuit optimization would
become a sequence of oracle queries. Can we build such an oracle and make it
usable in practice?

\subsection{Minimal Unitary Representative Maps}
\label{sec:murm-overview}

A \emph{minimal unitary representative map}
(\murm{}) 
maps a unitary to a smallest circuit that implements it.
In other words, it stores a representative minimal circuit for each equivalence class of circuits.
A \murm{}
has the informal signature
\[
    \text{\murm} :
    U \longmapsto
    \text{a smallest circuit in $\circs$ that implements $U$},
\]
where $\circs$ is a domain of circuits.
There can be several smallest circuits for a given unitary; the \murm{} picks one.

The simplest examples are gates themselves. The Hadamard and \textsc{cnot} examples are
\[
U_H = \frac{1}{\sqrt{2}}
\begin{pmatrix}
    1 & 1 \\
    1 & -1
\end{pmatrix},
\qquad
\text{\murm}(U_H) =
\begin{quantikz}[murm circuit, column sep=0.18cm]
    & \gate[style={murm gate}]{H} & \qw
\end{quantikz}.
\]
\[
U_{\textsc{cnot}} =
\begin{pmatrix}
    1 & 0 & 0 & 0 \\
    0 & 1 & 0 & 0 \\
    0 & 0 & 0 & 1 \\
    0 & 0 & 1 & 0
\end{pmatrix},
\qquad
\text{\murm}(U_{\textsc{cnot}}) =
\begin{quantikz}[murm circuit, row sep=0.12cm, column sep=0.18cm,
                 align equals at=1.5]
    & \ctrl[style={murm control},
            wire style={draw=murmcolor, line width=0.7pt}]{1} & \qw \\
    & \targ[style={murm target}]{} & \qw
\end{quantikz}.
\]
Without a primitive \textsc{swap} gate, the two-qubit \textsc{swap} unitary
maps to three \textsc{cnot}s as its smallest representative:
\[
U_{\textsc{swap}} =
\begin{pmatrix}
    1 & 0 & 0 & 0 \\
    0 & 0 & 1 & 0 \\
    0 & 1 & 0 & 0 \\
    0 & 0 & 0 & 1
\end{pmatrix},
\qquad
\text{\murm}(U_{\textsc{swap}}) =
\begin{quantikz}[murm circuit, row sep=0.12cm, column sep=0.18cm,
                 align equals at=1.5]
    & \ctrl[style={murm control},
            wire style={draw=murmcolor, line width=0.7pt}]{1}
    & \targ[style={murm target}]{}
    & \ctrl[style={murm control},
            wire style={draw=murmcolor, line width=0.7pt}]{1} & \qw \\
    & \targ[style={murm target}]{}
    & \ctrl[style={murm control},
            wire style={draw=murmcolor, line width=0.7pt}]{-1}
    & \targ[style={murm target}]{} & \qw
\end{quantikz}.
\]
Thus, even a small \murm{} quickly moves beyond one-gate identities and begins
to capture useful multi-gate circuits.

\paragraph{Synthesizing a \murm{}.}
The way we synthesize the map is simple: enumerate circuits in order of size.
We start with the empty circuit, then enumerate every one-gate circuit, every
two-gate circuit, and so on until we reach the size bound of $\circs$.
For each circuit $C$, we compute its unitary $U_C$. If the map does not yet
contain $U_C$, we insert the pair $U_C \mapsto C$; otherwise, we discard
$C$. Because we encounter shorter circuits first, the first circuit inserted
for a unitary is necessarily a smallest representative.

This synthesis happens once, offline. The resulting \murm{} can then be
reused across every input circuit we want to optimize. In this sense, the map
packages a large collection of rewrite rules without requiring us to discover
or state the rules individually: every circuit with unitary $U$ can be
replaced by \text{\murm}$(U)$.

\paragraph{Using a \murm{} efficiently and soundly.}
Storing an entire unitary matrix as a table key makes (1) the \murm{} large and (2) every lookup
unnecessarily expensive. In practice, we index the \murm{} by a short
\emph{fingerprint} of the unitary, a hash of its entries:
\[
    \widehat{\text{\murm}} :
    \operatorname{fp}(U) \longmapsto
    \text{a candidate smallest circuit for $U$}.
\]
A fingerprint match is only a candidate match. After a lookup, we compare the query
unitary with the unitary of the stored circuit and return the circuit only if
they are equivalent.

Floating-point representations of unitaries encounter arithmetic instability, potentially causing soundness bugs. 
Since we work with the standard discrete gate set, Clifford+$T$,
we observe instead that we can
represent matrix entries symbolically, in their \emph{cyclotomic representation}, and compare that exact representation.
This representation allows us to ensure soundness of our rewriting and not worry about numerical accuracy in our implementation. 

\paragraph{Global phase and canonicalization.}
Above, we defined a \murm{} as a map from unitaries to circuits. More precisely,
its keys are \emph{projective unitaries}: equivalence classes of unitaries up
to global phase. The matrices $U$ and $e^{i\phi}U$ describe the same observable
quantum evolution, so they must lead to the same \murm{} entry. We enforce this
by putting every unitary into a canonical global-phase form before hashing or
comparing it.

%% file: linear-pass.tex
Now that we have a \murm{}, we can view it as a large set of rewrite rules.
Each entry says that any subcircuit with unitary $U$ may be replaced by
\text{\murm}$(U)$, the smallest circuit in the domain that implements $U$.

Existing superoptimizers typically construct explicit rules between pairs of
equivalent circuits and then search for ways to apply them to an
input~\cite{xu2022quartz,xu2023synthesizing,li2024quarl,xu2025optimizing,yang2026quasar}. A
rule such as
\[
\begin{quantikz}[murm circuit, row sep=0.12cm, column sep=0.18cm,
                 align equals at=1.5]
    & \gate[style={murm gate}]{H}
    & \ctrl[style={murm control},
            wire style={draw=murmcolor, line width=0.7pt}]{1}
    & \gate[style={murm gate}]{H} & \qw \\
    & \gate[style={murm gate}]{H}
    & \targ[style={murm target}]{}
    & \gate[style={murm gate}]{H} & \qw
\end{quantikz}
\;\longrightarrow\;
\begin{quantikz}[murm circuit, row sep=0.12cm, column sep=0.18cm,
                 align equals at=1.5]
    & \targ[style={murm target}]{} & \qw \\
    & \ctrl[style={murm control},
            wire style={draw=murmcolor, line width=0.7pt}]{-1} & \qw
\end{quantikz},
\]
which flips the direction of a \textsc{cnot} conjugated by Hadamards, is stored
as this pair of circuits and fired wherever the left-hand side is found.
This organization
is problematic in three ways, each of which a \murm{} lets us reconsider.

\begin{itemize}
    \item \textbf{Syntactic rules.} An explicit circuit-to-circuit rule only
    recognizes its particular left-hand pattern. Semantically equivalent
    subcircuits with different gates or shapes require more rules.
    \emph{A \murm{} entry is semantic: it applies to every subcircuit with
    unitary $U$ and returns the same smallest representative.}

    \item \textbf{Repeated matching.} Existing superoptimizers search the input circuit
    separately for every rule. So, matching becomes expensive as
    the rule set grows. \emph{We reverse the search: enumerate the
    subcircuits in the input and query the \murm{} to discover which can simplify.}

    \item \textbf{Rewrite ordering.} Rewrites can expose or hide other matches,
    so a superoptimizer must choose an application order. Existing systems
    explore this combinatorial space using cost-guided backtracking, beam
    search, reinforcement
    learning, or equality
    saturation~\cite{yang2026quasar,xu2022quartz,xu2023synthesizing,li2024quarl}.
    \emph{We instead make a fast, greedy left-to-right pass and repeat it to a
    fixpoint.}
\end{itemize}

\begin{figure*}[t]
    \centering
    \footnotesize
    \setlength{\tabcolsep}{0pt}
    \begin{tabular}{@{}c@{\hspace{1.5em}}c@{\hspace{1.5em}}c@{}}
        \textbf{matched subcircuit (25 gates)}
        &
        &
        \textbf{replacement (5 gates)}
        \\[0.35em]
        \begin{quantikz}[murm circuit, baseline=(current bounding box.center),
                         row sep=0.12cm, column sep=0.10cm]
            \lstick{$q_5$}
            & \qw
            & \qw
            & \ctrl[style={murm control},
                    wire style={draw=murmcolor,line width=0.7pt}]{2}
            & \gate[style={murm gate}]{T}
            & \qw
            & \targ[style={murm target}]{}
            & \gate[style={murm gate}]{T^\dagger}
            & \targ[style={murm target}]{}
            & \ctrl[style={murm control},
                    wire style={draw=murmcolor,line width=0.7pt}]{2}
            & \qw
            & \qw
            & \qw
            & \ctrl[style={murm control},
                    wire style={draw=murmcolor,line width=0.7pt}]{2}
            & \gate[style={murm gate}]{T}
            & \qw
            & \targ[style={murm target}]{}
            & \gate[style={murm gate}]{T^\dagger}
            & \targ[style={murm target}]{} & \qw \\
            \lstick{$q_6$}
            & \ctrl[style={murm control},
                    wire style={draw=murmcolor,line width=0.7pt}]{1}
            & \qw
            & \qw
            & \qw
            & \ctrl[style={murm control},
                    wire style={draw=murmcolor,line width=0.7pt}]{1}
            & \ctrl[style={murm control},
                    wire style={draw=murmcolor,line width=0.7pt}]{-1}
            & \gate[style={murm gate}]{T}
            & \ctrl[style={murm control},
                    wire style={draw=murmcolor,line width=0.7pt}]{-1}
            & \qw
            & \gate[style={murm gate}]{X}
            & \ctrl[style={murm control},
                    wire style={draw=murmcolor,line width=0.7pt}]{1}
            & \qw
            & \qw
            & \qw
            & \ctrl[style={murm control},
                    wire style={draw=murmcolor,line width=0.7pt}]{1}
            & \ctrl[style={murm control},
                    wire style={draw=murmcolor,line width=0.7pt}]{-1}
            & \gate[style={murm gate}]{T}
            & \ctrl[style={murm control},
                    wire style={draw=murmcolor,line width=0.7pt}]{-1} & \qw \\
            \lstick{$q_8$}
            & \targ[style={murm target}]{}
            & \gate[style={murm gate}]{T}
            & \targ[style={murm target}]{}
            & \gate[style={murm gate}]{T^\dagger}
            & \targ[style={murm target}]{}
            & \gate[style={murm gate}]{T}
            & \qw
            & \qw
            & \targ[style={murm target}]{}
            & \gate[style={murm gate}]{T^\dagger}
            & \targ[style={murm target}]{}
            & \gate[style={murm gate}]{T}
            & \targ[style={murm target}]{}
            & \gate[style={murm gate}]{T^\dagger}
            & \targ[style={murm target}]{}
            & \gate[style={murm gate}]{T}
            & \qw
            & \qw & \qw
        \end{quantikz}
        &
        $\xrightarrow{\quad\murm\quad}$
        &
        \begin{quantikz}[murm circuit, baseline=(current bounding box.center),
                         row sep=0.12cm, column sep=0.20cm]
            \lstick{$q_5$}
            & \gate[style={murm gate}]{S}
            & \ctrl[style={murm control},
                    wire style={draw=murmcolor,line width=0.7pt}]{2}
            & \qw & \qw \\
            \lstick{$q_6$}
            & \gate[style={murm gate}]{X}
            & \qw
            & \qw & \qw \\
            \lstick{$q_8$}
            & \gate[style={murm gate}]{T^\dagger}
            & \targ[style={murm target}]{}
            & \gate[style={murm gate}]{S} & \qw
        \end{quantikz}
    \end{tabular}
    \caption{A large semantic rewrite found in practice: a 25-gate subcircuit
    replaced by a five-gate circuit with the same unitary.}
    \Description{A 25-gate circuit over qubits 5, 6, and 8 is
    replaced by a five-gate circuit containing X, S, inverse T, \textsc{cnot}, and S
    gates.}
    \label{fig:large-semantic-rewrite}
\end{figure*}
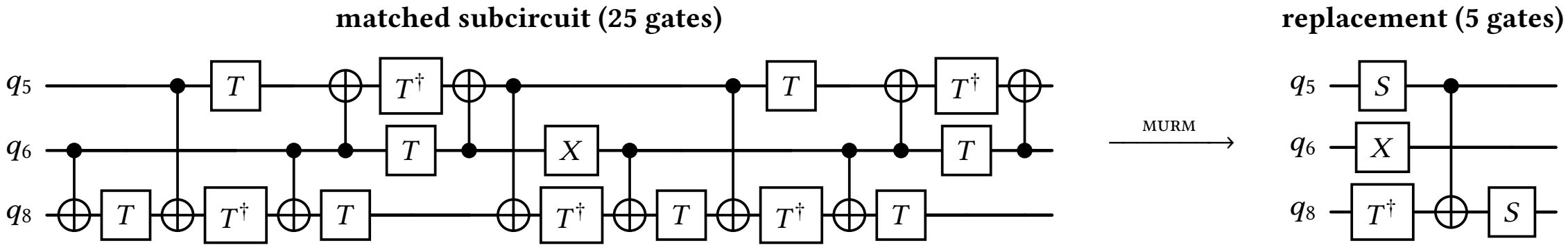

\Cref{fig:large-semantic-rewrite} shows the practical consequence of \murm{}s. A
25-gate subcircuit found in a real input has the same unitary as a five-gate
circuit. A rewrite-rule system would need this particular left-hand pattern
in its rule library, or would have to serendipitously compose a long sequence of rewrites. A \murm{} discovers the replacement directly from the
subcircuit's unitary.

\paragraph{A left-to-right scan.}
We scan the circuit from left to right, constructing on the fly an ordered set of subcircuits of a fixed bound on size (e.g., up to 20 gates and 3 qubits).
For each subcircuit, we compute its unitary, query the \murm{}, and install any
smaller representative.
Because our algorithm is a fast left-to-right scan of a given circuit, we can afford to run it multiple times.
Indeed, we run this process to a fixpoint, repeating the left-to-right scan until no further replacements are found.
With fixed bounds, only a bounded number of candidates end at each gate,
so our formal result bounds a pass by $O(n)$ candidate iterations.

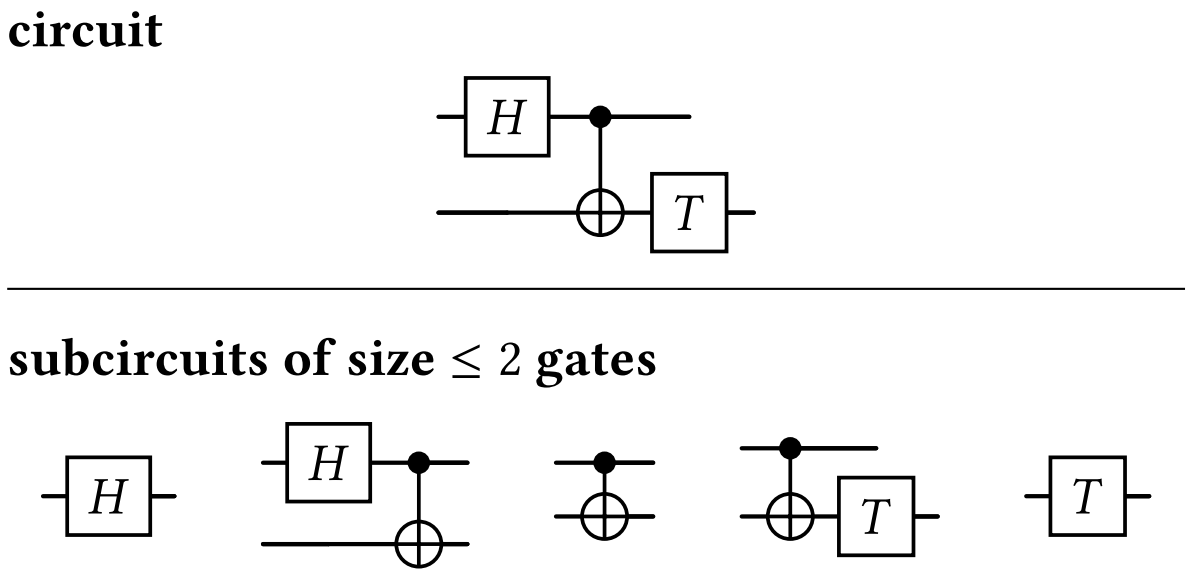
\begin{figure}[t]
    \centering
    \begin{minipage}{0.92\columnwidth}
        \raggedright
        \textbf{circuit}\par
        \vspace{0.15em}
        \centering
        \begin{quantikz}[murm circuit, row sep=0.12cm, column sep=0.18cm]
            & \gate[style={murm gate}]{H}
            & \ctrl[style={murm control},
                    wire style={draw=murmcolor,line width=0.7pt}]{1} & \qw \\
            & \qw
            & \targ[style={murm target}]{}
            & \gate[style={murm gate}]{T} & \qw
        \end{quantikz}

        \vspace{0.25em}

        \rule{\linewidth}{0.4pt}

        \vspace{0.4em}

        \raggedright
        \textbf{subcircuits of size $\leq 2$ gates}\par
        \vspace{0.25em}
        \centering
        \setlength{\tabcolsep}{5pt}
        \begin{tabular}{@{}c c c c c@{}}
            \begin{quantikz}[murm circuit, column sep=0.16cm]
                & \gate[style={murm gate}]{H} & \qw
            \end{quantikz}
            &
            \begin{quantikz}[murm circuit, row sep=0.12cm, column sep=0.16cm]
                & \gate[style={murm gate}]{H}
                & \ctrl[style={murm control},
                        wire style={draw=murmcolor,line width=0.7pt}]{1} & \qw \\
                & \qw
                & \targ[style={murm target}]{} & \qw
            \end{quantikz}
            &
            \begin{quantikz}[murm circuit, row sep=0.12cm, column sep=0.16cm]
                & \ctrl[style={murm control},
                        wire style={draw=murmcolor,line width=0.7pt}]{1} & \qw \\
                & \targ[style={murm target}]{} & \qw
            \end{quantikz}
            &
            \begin{quantikz}[murm circuit, row sep=0.12cm, column sep=0.16cm]
                & \ctrl[style={murm control},
                        wire style={draw=murmcolor,line width=0.7pt}]{1} & \qw \\
                & \targ[style={murm target}]{}
                & \gate[style={murm gate}]{T} & \qw
            \end{quantikz}
            &
            \begin{quantikz}[murm circuit, column sep=0.16cm]
                & \gate[style={murm gate}]{T} & \qw
            \end{quantikz}
        \end{tabular}
    \end{minipage}
    \caption{All connected subcircuits of 
    at most two gates.}
    \Description{A two-qubit circuit containing a Hadamard, a \textsc{cnot}, and a T
    gate, followed by diagrams of its three one-gate and two connected
    two-gate subcircuits.}
    \label{fig:two-qubit-subcircuits}
\end{figure}

\Cref{fig:two-qubit-subcircuits} makes this enumeration concrete on a tiny toy example. The
three gates are $g_1=H(q_0)$, $g_2=\textsc{cnot}(q_0,q_1)$, and
$g_3=T(q_1)$. With a two-gate bound on subcircuit size, the scan constructs for the queries the five subcircuits
shown in the figure: three have one gate and two have two gates. The pair
$[g_1,g_3]$ is not included: its gates act on different qubits and therefore
do not form a \emph{connected} subcircuit.

\paragraph{Making the scan fast.}
A direct implementation would reconstruct a unitary from scratch for every
subcircuit, repeating most of the same matrix multiplications. Instead, each
active subcircuit stores its exact unitary. Extending the subcircuit by one gate then
requires only one incremental update, and the resulting unitary can be queried
immediately. 
We also notice that the same subcircuit frequently recurs on different qubits.
Renumbering the qubits a subcircuit
touches to a canonical form (e.g., $0,1,\dots$) makes those recurring circuits syntactically identical, so we memoize the
lookup, keyed by the subcircuit in this canonical form and storing its unitary
alongside the answer the \murm{} gave---misses included, so they are never
retried. A repeat then costs
one hash lookup instead of a matrix product and a map query. Together, these optimizations aim to make \murm{} lookup as fast as possible.

%% file: murm-synthesis.tex
This section defines minimal unitary representative maps and explains how to
synthesize them. We begin with the necessary foundations for quantum circuits
and their semantics.

\subsection{Quantum Circuits and Their Semantics}
\label{sec:quantum-circuit-semantics}

\paragraph{Circuits.}
A quantum circuit $C$ is a sequence of gates acting on a fixed set of qubits.
We write $\lvert C\rvert$ for the number of gates in $C$ and $\varepsilon$ for the
empty circuit.
The \emph{semantics} of $C$, written $\sem{C}$, is the unitary
matrix obtained by composing its gates in execution order. If $C$ acts on $n$
qubits, then $\sem{C}$ is a $2^n\times 2^n$ complex matrix, and
$\sem{\varepsilon} = I$.

For the purposes of this paper, we focus on circuits over a finite gate set, namely, the standard Clifford+$T$ gate
set that is popular in fault-tolerant computation.
In principle, however, our approach applies to any finite gate set.
\Cref{fig:clifford-t-semantics} gives the semantics of its gates.
We write $G_i$ for a one-qubit
gate $G$ acting on qubit $i$, and $\operatorname{\textsc{cnot}}_{i,j}$ for a controlled-NOT gate
whose control is qubit $i$ and whose target is qubit $j$.

\begin{figure}[t]
    \centering
    \setlength{\tabcolsep}{0.9em}
    \begin{tabular}{@{}c c@{}}
        $\displaystyle
        \sem{H} = \frac{1}{\sqrt{2}}
        \begin{pmatrix}
            1 & 1 \\
            1 & -1
        \end{pmatrix}$
        &
        $\displaystyle
        \sem{S} =
        \begin{pmatrix}
            1 & 0 \\
            0 & i
        \end{pmatrix}$
        \\[1.1em]
        $\displaystyle
        \sem{T} =
        \begin{pmatrix}
            1 & 0 \\
            0 & e^{i\pi/4}
        \end{pmatrix}$
        &
        $\displaystyle
        \sem{\operatorname{\textsc{cnot}}_{1,2}} =
        \begin{pmatrix}
            1 & 0 & 0 & 0 \\
            0 & 1 & 0 & 0 \\
            0 & 0 & 0 & 1 \\
            0 & 0 & 1 & 0
        \end{pmatrix}$
    \end{tabular}
    \caption{Semantics of the Clifford+$T$ gates we use.}
    \Description{Matrices for the Hadamard, S, T, and controlled-NOT quantum
    gates.}
    \label{fig:clifford-t-semantics}
\end{figure}

\paragraph{Circuit equivalence.}
Two circuits are equivalent when they have the same unitary up to \emph{global phase}: multiplying
every amplitude by the same complex number $e^{i\theta}$ does not change the
outcome of a computation. Formally,
\[
    C_1 \equiv C_2
    \quad\Longleftrightarrow\quad
    \sem{C_1}
      = e^{i\theta}\sem{C_2}
    \quad\text{for some }\theta\in\mathbb R.
\]
This notion of equivalence is preserved by composition, so replacing
a subcircuit by an equivalent one preserves the semantics of the entire
circuit up to global phase.

It is useful to assign all matrices that differ only by global phase a single
canonical form, so we can compare equivalence syntactically. Fix any deterministic rule that picks a nonzero entry of a
matrix---say, the first nonzero entry in row-major order---and write $u$ for
that \emph{pivot} entry of $U$. We define
\[
    \canon(U)=\frac{\lvert u\rvert}{u}\,U,
\]
which makes the pivot positive and real. Scaling $U$ by a phase does not
change which entries are nonzero, so the rule picks the same position for $U$
and $e^{i\theta}U$; it multiplies the pivot by $e^{i\theta}$, which the factor
$\lvert u\rvert/u$ then cancels.

\begin{example}[Canonicalization in three steps]
\label{ex:canon}
Let $C = S;H;S;H;S$. Composing its five gates gives
\[
    \sem{C}
      = \frac{e^{i\pi/4}}{\sqrt2}
        \begin{pmatrix}
            1 & 1 \\
            1 & -1
        \end{pmatrix}
      = e^{i\pi/4}\,\sem{H},
\]
so $\sem{C}$ is $\sem{H}$ scaled by a phase, and comparing the two matrices
entry by entry finds no match. 
The canonicalization rule picks
the top-left entry of $\sem{C}$ as the pivot, namely $u=e^{i\pi/4}/\sqrt2$, for
which $\lvert u\rvert/u=e^{-i\pi/4}$; multiplying through by that factor leaves
$\canon(\sem{C})=\sem{H}$. Running the same process on $\sem{H}$ picks
$u=1/\sqrt2$, so $\canon(\sem{H})=\sem{H}$.
The five-gate circuit and the one-gate circuit $H$ therefore share a single
\murm{} entry, whose value is $H$, and a lookup on $C$ returns it.
\end{example}

\begin{lemma}[Canonical form]
\label{lem:canon}
For all unitaries $U$ and $V$ of equal dimension,
\[
    \canon(U)=\canon(V)
    \quad\Longleftrightarrow\quad
    U=e^{i\theta}V\text{ for some }\theta\in\mathbb R.
\]
\end{lemma}

Canonicalization therefore lets us treat circuit equivalence as syntactic
equality between canonical matrices.
We omit paper proofs throughout: every lemma and theorem we state is
machine-checked in Lean~\cite{moura2021lean4}.

\subsection{Synthesizing a \murm{}}
\label{sec:synthesis}

With semantics and canonical forms in hand, we can define the map at the center
of our approach and give the algorithm that builds it. A minimal unitary
representative map (\murm{}) answers a single question: given a unitary, what
is the smallest circuit implementing it?
The map is always taken over some fixed space of circuits, so we begin there.

\paragraph{The space of circuits.}
Let $\circs$ be the finite set of all circuits over a chosen gate set that act on
$n$ qubits and use at most $k$ gates. This is the space the map draws its
answers from; we fix $n$ and $k$ until the end of the section.

\paragraph{Defining a \murm{}.}
A \murm{} maps unitary matrices to circuits in $\circs$. The keys of the \murm{} are
canonicalized: a unitary $U$ is looked up as $\canon(U)$, so all matrices that
differ only by global phase share a single entry. The map is partial, since a
bounded space of circuits cannot implement every unitary.

\begin{definition}[\murm{}]
\label{def:murm}
A \emph{minimal unitary representative map} over $\circs$ is a partial map
$M$ from unitaries to circuits in $\circs$ such that:
\begin{itemize}
    \item \emph{Soundness}: If $M(U)$ is defined, $\canon(\sem{M(U)})=U$.
    \item \emph{Minimality}:
    $\forall C\in\circs$ s.t. $\canon(\sem{C})=U$,
    $\lvert M(U)\rvert\leq\lvert C\rvert$.
\end{itemize}
\end{definition}

Soundness means that the circuit $M(U)$ implements $U$. Minimality means that
no circuit in $\circs$ implements $U$ with fewer gates.

\paragraph{Breadth-first synthesis.}
\Cref{alg:murm-synthesis} builds a \murm{} by enumerating circuits in
order of size. It keeps a map $M$ and a \emph{frontier} $\Frontier$ of circuits of the
current size. Each round extends every circuit in the frontier by one gate and
inserts the result if its canonical unitary has no entry yet; the newly
inserted circuits form the next frontier. Because rounds proceed in order of
size, the first circuit inserted for a unitary is a smallest one, which gives
minimality. Later rediscoveries are discarded, and the enumeration order breaks
ties between distinct smallest circuits.

\begin{algorithm}[t!]
\caption{\murm{} synthesis}
\label{alg:murm-synthesis}
\begin{algorithmic}[1]
    \State $M \gets \{\canon(I)\mapsto\varepsilon\}$
    \State $\Frontier \gets \{\varepsilon\}$
    \For{$\mathit{size} \gets 1$ \textbf{to} $k$}
        \State $\Frontier' \gets \emptyset$
        \ForAll{$C\in \Frontier$ and gates $g$}
            \State $U \gets \canon(\sem{C;g})$
            \If{$M(U)$ is undefined}
                \State $M(U) \gets C;g$
                \State add $C;g$ to $\Frontier'$
            \EndIf
        \EndFor
        \State $\Frontier \gets \Frontier'$
    \EndFor
    \State \Return $M$
\end{algorithmic}
\end{algorithm}

To keep enumeration from exploding, the algorithm extends only the
circuits it stored in $M$, not every circuit it built. Discarding the rest of the circuits does not impact minimality: If two circuits are equivalent, then appending a gate $g$ to
both results in equivalent circuits.
Every unitary reachable by extending a discarded circuit is reachable
by extending the stored representative.

\begin{theorem}[Synthesis]
\label{thm:synthesis}
\Cref{alg:murm-synthesis} returns a \murm{} over $\circs$.
\end{theorem}

Note that the algorithm can be terminated early, before reaching the size bound $k$. It still returns a sound \murm{} over the smaller space of circuits it enumerated.

\subsection{Efficiency and Correctness Considerations}
\label{sec:considerations}

There are two challenges with implementing \cref{alg:murm-synthesis} in practice: (1) the map can be enormous, and (2) the unitary equality for lookup must be
decided exactly.

\paragraph{Fingerprints.}
A \murm{} holds hundreds of thousands to tens of millions of entries, and its
keys (unitaries) are expensive to store. Comparing
unitaries entry by entry on every lookup is also slow. We therefore key the map by a
\emph{fingerprint} of the canonical unitary---for example, a 64-bit hash of
its entries---so that no unitary is stored at all:
\[
    \widehat M : \operatorname{fp}(U) \longmapsto \text{a circuit}.
\]
A fingerprint is lossy, since distinct unitaries can have the same fingerprint. \Cref{alg:murm-lookup} shows how to soundly query $\widehat M$: to ensure that no collision occurred, we rebuild the circuit's unitary and compare it against the query unitary.
 A collision therefore may cost a missed rewrite, not an incorrect
one. 

\input{interning-figure}

\paragraph{Interned circuits.}
Fingerprinting shrinks the keys of the map; its values (circuits) need the
same treatment, since storing $c$ circuits of up to $k$ gates each
costs $O(ck)$ space.
We exploit the fact that \cref{alg:murm-synthesis} extends only circuits
it has already stored, so the stored circuits are \emph{closed under prefixes}: each
one is a shorter stored circuit followed by one gate.

To compactly represent \murm{} circuits, we \emph{intern} them in a tree data structure: a tree rooted at the empty circuit
$\varepsilon$. Each node stores only the last gate of its circuit and the index
of its parent, the node holding everything before that gate; the circuit itself
is recovered by walking to the root.

\Cref{fig:interning} shows six circuits stored this way. Each edge is labeled
with the gate that the child adds, so node $6$ denotes $H;T;H$ and node $3$ denotes $H;T$. No child of
node $1$ adds $H$, because $H;H$ recomputes the identity that $\varepsilon$
already represents.
A prefix shared by a thousand circuits is thus stored once, and a node is a
fixed fifteen bytes---eight of fingerprint, four of parent index, three of
gate---whatever the length of the circuit it denotes. A map holding $c$
circuits at each width up to $n$ therefore takes $15nc$ bytes.

\begin{algorithm}[t]
\caption{Efficient \murm{} lookup}
\label{alg:murm-lookup}
\begin{algorithmic}[1]
    \Require a unitary $U$ and a fingerprinted map $\widehat M$
    \State $V \gets \canon(U)$
    \State $C \gets \widehat M(\operatorname{fp}(V))$
    \If{$C$ is undefined \textbf{or} $\canon(\sem{C})\neq V$}
        \State \Return undefined
    \EndIf
    \State \Return $C$
\end{algorithmic}
\end{algorithm}

\paragraph{Exact arithmetic.}
Checking equivalence of two unitaries can be problematic with floating-point arithmetic. Rounding error accumulates as gates are
composed, and a tolerance-based comparison errs in both directions: it can
accept two circuits that are not equivalent, and reject two that are.

Since we are dealing with Clifford+$T$ circuits, 
we can represent their unitaries exactly using a symbolic representation instead of a numerical one.
Every entry of a unitary matrix of a Clifford+$T$
circuit lies in the \emph{cyclotomic ring}
$\mathbb Z[\tfrac{1}{\sqrt 2},i]$ (see, e.g.,~\cite{giles2013exact,kliuchnikov2013fast}).
Writing $\omega = e^{i\pi/4}$, every element of that ring can be put in the form
\[
    \frac{a + b\,\omega + c\,\omega^2 + d\,\omega^3}{\sqrt 2^{\,k}},
\]
where $a,b,c,d,k\in\mathbb Z$ and $k\geq 0$, so a matrix entry is a five-tuple of integers $(a,b,c,d,k)$.
We perform all operations in this
ring---composing gates, canonicalizing, and the final comparison---so the
arithmetic is integer arithmetic and every comparison is exact.
Canonicalization is the one step that needs care, since dividing by
$\lvert u\rvert$---the modulus of the pivot entry $\canon$ picks---would leave
the ring.
\Cref{app:cyclotomic} gives the construction we use instead and shows that it
decides the same equality as \cref{lem:canon}.

%% file: interning-figure.tex
\begin{figure}[t]
    \centering
    \begin{tikzpicture}[
        node/.style={draw=murmcolor, line width=0.7pt, circle, fill=white,
                      inner sep=0pt, minimum size=5.6mm, font=\small},
        link/.style={draw=murmcolor, line width=0.7pt, shorten >=1pt,
                     -{Latex[length=1.3mm,width=1.1mm]}},
        glab/.style={font=\scriptsize, inner sep=1.5pt, midway, sloped, fill=white},
        denote/.style={font=\scriptsize, inner sep=1pt, text=black!55}
    ]
        \node[node] (n0) at (0,0)          {$0$};
        \node[node] (n1) at (1.55,0.6)    {$1$};
        \node[node] (n2) at (1.55,-0.6)   {$2$};
        \node[node] (n3) at (3.10,0.95)    {$3$};
        \node[node] (n4) at (3.10,-0.25)   {$4$};
        \node[node] (n5) at (3.10,-0.95)   {$5$};
        \node[node] (n6) at (4.65,0.95)    {$6$};

        \node[denote, below=1pt of n0] {$\varepsilon$};
        \node[denote, below=1pt of n6] {$H;T;H$};

        \draw[link] (n0) -- node[glab, above] {$H$} (n1);
        \draw[link] (n0) -- node[glab, below] {$T$} (n2);
        \draw[link] (n1) -- node[glab, above] {$T$} (n3);
        \draw[link] (n2) -- node[glab, above] {$H$} (n4);
        \draw[link] (n2) -- node[glab, below] {$T$} (n5);
        \draw[link] (n3) -- node[glab, above] {$H$} (n6);
    \end{tikzpicture}
    \caption{Interned circuits, over the gate set $\{H,T\}$.}
    \Description{A tree of six numbered nodes rooted at the empty circuit,
    with each edge labeled by the single gate that the child node adds to its
    parent.}
    \label{fig:interning}
\end{figure}
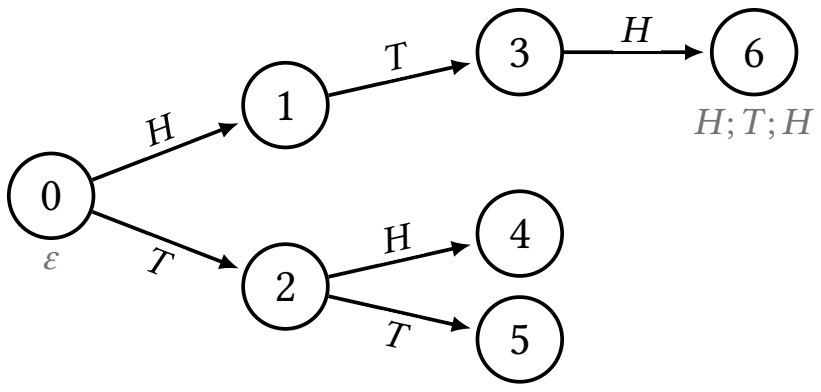

%% file: algorithm.tex
We now present the \murm{}-based optimization algorithm and then show how to implement it
efficiently.

\subsection{The Algorithm}
\label{sec:pass-algorithm}

The optimizer takes a circuit and a \murm{}, and returns an optimized circuit.
First, suppose we have a set of subcircuits, $\mathsf{SubCirc}$, of the input circuit.
The optimizer asks the \murm{} whether it knows something smaller for each
$W\in\mathsf{SubCirc}$ and installs the replacements it offers. This presentation is
independent of how $\mathsf{SubCirc}$ is chosen. Our implementation constructs one
such set on the fly using the anchored connected-subcircuit enumeration defined
in \Cref{app:full-algorithm}.
This is relatively standard and we therefore relegate the details to the appendix.

To make the enumeration of subcircuits manageable in practice, we
bound the number of
qubits a subcircuit may touch by $q$ and the number of gates it may contain by
$\ell$, which keeps its unitary small enough to compute. 
(In practice, it is useful to set $\ell$ larger than the largest circuit in the \murm{}.)

\paragraph{The linear-scan optimization.}
\Cref{alg:linear-pass} examines the subcircuits in $\mathsf{SubCirc}$ in order of their last
gate and rewrites greedily. Whenever a \murm{} lookup returns a strictly
smaller circuit, the replacement is installed, and the subcircuits overlapping it
are abandoned so that no gate is rewritten twice.

\begin{algorithm}[t]
\caption{Linear-scan optimization}
\label{alg:linear-pass}
\begin{algorithmic}[1]
    \Require a circuit $C$ and a \murm{} $M$
    \Function{Optimize}{$C$, $M$}
        \State let $\mathsf{SubCirc}$ be a set of subcircuits of $C$
        \ForAll{$W\in\mathsf{SubCirc}$, ordered by last gate}
            \State $W' \gets M(\canon(\sem{W}))$
            \If{$W'$ is defined \textbf{and} $\lvert W'\rvert<\lvert W\rvert$}
                \State replace $W$ with $W'$ in $C$
                \State skip the subcircuits that overlap $W$
            \EndIf
        \EndFor
        \State \Return $C$
    \EndFunction
\end{algorithmic}
\end{algorithm}

Every replacement is sound. The \murm{} guarantees $W'\equiv W$, and the
condition on $\mathsf{SubCirc}$ guarantees that the members of $W$ can be brought
together, rewritten, and the skipped gates returned to their places. Thus,
installing $W'$ in place of $W$ leaves the surrounding circuit alone (see \Cref{app:full-algorithm}).

\begin{theorem}[Soundness]
\label{thm:pass-sound}
For every circuit $C$ and every \murm{} $M$,
$
    \Call{Optimize}{C,M}\equiv C$
    and
    $\lvert\Call{Optimize}{C,M}\rvert\leq\lvert C\rvert
$.
\end{theorem}

For the on-the-fly enumeration of \Cref{app:full-algorithm} and a fixed bound on
subcircuit size, the algorithm runs in time linear in the size of the input circuit.
This makes the algorithm fast, though one has to implement it carefully, as we see next.

\subsection{Incrementality and Fixpoints}
\label{sec:efficient}

\Cref{alg:linear-pass} is easy to implement, but a naive implementation can be very slow: it builds every candidate subcircuit and every subcircuit's unitary
from scratch. Instead, we can build both \emph{incrementally} and memoize the results of the \murm{} lookups to avoid repeating them.

Additionally, because the linear scan is fast, we can afford to run \Cref{alg:linear-pass} repeatedly until it reaches a fixpoint, as each iteration may expose new opportunities for optimization!

\paragraph{Incremental unitaries.}
\Cref{alg:linear-pass} walks the circuit from left to right and every \murm{} query needs the queried subcircuit's unitary. Building
each of those unitaries from scratch would dominate everything else the pass
does---and it would also be redundant, because consecutive subcircuits overlap
almost entirely. A subcircuit the scan is about to consider is usually one it has
just considered with a single gate appended, so rather than recompute its unitary
we take the one we already have and extend it.
Concretely, having computed the unitary of $g_1;\dots;g_n$, the unitary of
$g_1;\dots;g_n;g_{n+1}$ follows by multiplying by the unitary of $g_{n+1}$.

Additionally, 
 we observe that the same subcircuit \emph{shape} often recurs heavily.
 However, the same subcircuit will appear applied to different subsets of the qubits.
 But these subcircuits ultimately denote the same unitary transformation.
 Therefore, to minimize \murm{} lookups, we can canonicalize subcircuits---by giving their qubits canonical names---and memoize the results of past \murm{} lookups for a given subcircuit shape. A memoization hit skips both the unitary computation and the lookup.

\paragraph{Incremental fixpoint optimization.}
A single pass of \cref{alg:linear-pass} may expose new optimization opportunities. 
Since, as discussed, the pass is fast---it's just a linear scan through a circuit---we can afford to run it again.
Indeed, we run \Cref{alg:linear-pass}
repeatedly to a fixpoint, until it leaves the circuit unchanged.
In subsequent iterations, the only subcircuits where a rewrite may be possible are those that overlap with a replacement made in the previous iteration---the \emph{diff}.
So, to avoid wasted attempts at rewriting in later iterations, we only focus on subcircuits that overlap with the diff.

%% file: evaluation.tex
\input{rq1-figure}
\input{rq2-figures}

We implemented our approach in the \href{https://github.com/qqq-wisc/tzap}{\tool{}} optimizer, written in Rust~\cite{albarghouthi2026tzap}.
It accepts circuits in a subset of OpenQASM 2.0.
To ensure the correctness of our Rust implementation, we evaluated \tool on a large set of small circuits and formally verified equivalence of the optimized and original circuits using \textsc{qcec}~\cite{burgholzer2021qcec}.

\paragraph{Research questions}
We ask:
\begin{researchquestions}
  \item \label{rq:synthesis} How long does it take to construct a \murm{}, how
    large is the result, and how do both grow with the qubit count and the
    number of circuits stored?
  \item \label{rq:comparison} How does \tool compare to state-of-the-art
    optimizers, in both optimization quality and runtime?
  \item \label{rq:incremental} 
  How are \tool's speed and its reductions affected by the incremental techniques described in \cref{sec:efficient}, iteration to a fixpoint,
    and the size of the \murm{}?
\end{researchquestions}

\subsection{RQ\ref{rq:synthesis}: The Cost of Synthesizing a \murm{}}
\label{sec:rq-synthesis}

\begin{takeaway}
Synthesizing a \murm{} costs time and space linear in the entries it stores, and only takes milliseconds for our default \murm{} configuration.
\end{takeaway}

\Cref{alg:murm-synthesis} synthesizes a \murm{} by enumerating circuits in
order of size.
We measure its time and space while sweeping the entry cap $c$ from
$1{,}000$ to $10{,}000{,}000$ and the qubit bound $n$ from 1 to 5.

\Cref{fig:rq1-cost} reports the results.
Both time and space grow linearly with the cap $c$ at
every qubit count. 
Size grows exactly linearly: interning makes every entry
fifteen bytes whatever circuit it stores (\cref{sec:considerations}), so a map
is $15nc$ bytes plus a header. Time grows linearly too, because the enumeration extends
only the circuits it kept, once per gate in the library, so the work per entry
stored is constant. Below $c\approx50{,}000$ process startup dominates. \cref{app:basis} shows similar results for an alternative gate set.

Qubit count should in principle cost exponentially more time, since an entry at bound $n$
composes $2^n\times2^n$ matrices. In practice the \murm{} needs only small
qubit counts, and at that scale the growth is mild: the cost per entry rises
from $266$\,ns at $n=1$ to $958$\,ns at $n=5$, a factor of $3.6$,
while the matrices grow from $2\times2$ to $32\times32$.

In RQ2, the \murm{} we use only takes $0.15$ seconds to synthesize and $9$\,MB to store.
\subsection{RQ\ref{rq:comparison}: Comparison with Existing Optimizers}
\label{sec:rq-comparison}

\begin{takeaway}
\tool finishes all $135$ benchmarks at a median of $0.08$ seconds, orders of magnitude faster than other tools, while providing the largest reductions in total and two-qubit
gate counts. On non-Clifford rotations it is competitive with the two tools
built for them.
\end{takeaway}

\paragraph{Benchmarks}
We combine four existing benchmark sets: (1) The \emph{Feynman} suite~\cite{amy2019formal} is the
standard arithmetic and reversible-logic benchmark set. (2) \emph{Cobble}~\cite{yuan2026cobble} emits block-encoding circuits
for quantum linear algebra. We use it to build
incrementally larger block-encoding circuits, from $2K$ to $11M$
gates---the largest circuits in the evaluation.
We also take the suites of (3) \textsc{guoq}~\cite{xu2025optimizing}, the
optimizer we run below through Wisq, and (4) Quasar~\cite{yang2026quasar}.

Removing circuits under $1{,}000$ gates leaves $135$ circuits, spanning
$1K$ to $11M$ gates with a median of $18K$; $46$ exceed a hundred thousand gates and five exceed ten
million (\cref{app:benchmarks}).
Most circuits are Clifford+$T$, but some include arbitrary Z-rotations. Like
\textsc{voqc}, Feynman, and \textsc{popqc}, \tool handles them with a standard rotation-merging pass~\cite{nam2018automated}.

\paragraph{Tools and setup}
We compare against three traditional optimizers---Qiskit~\cite{javadiabhari2024qiskit}
at optimization level~3, \textsc{voqc}~\cite{hietala2021verified}, and
\textsc{popqc}~\cite{liu2025popqc}, the parallel successor to
\textsc{oac}~\cite{arora2025local}---and two search-based superoptimizers:
Wisq~\cite{xu2025optimizing,molavi2026wisq} by simulated annealing and
Quasar~\cite{yang2026quasar} by equality saturation. 
For non-Clifford rotations,
we add Feynman~\cite{amy2019formal} and
QuiZX~\cite{quizx2022,kissinger2020pyzx}, the Rust port of PyZX.

Each tool--circuit combination receives $8$ cores, $32$\,GB of memory, and
three hours on identical cluster machines; \cref{app:configs} gives the invocations.

\paragraph{\tool's configuration}
We run \tool with a \murm{} bounded at three qubits, $200{,}000$ entries per
qubit count, and construct subcircuits of at most $\ell=25$ gates (\cref{sec:rq-incremental}
studies the tradeoffs of a larger map.)

\paragraph{Traditional optimizers}
\Cref{fig:rq2-speedup} reports the speedup and \cref{fig:rq2-reduction} the
gate reduction, on each of three metrics: total gates, two-qubit gates, and
non-Clifford rotations.

\textsc{popqc} is the fastest tool we compare against, and \tool is faster
than it on every one of the $135$ benchmarks and reduces more of the gates on
$114$ of them (see histograms in \Cref{fig:rq2-reduction}).
\tool finishes all $135$ in a median of $0.08$ seconds against $0.97$ for \textsc{popqc}. \tool
runs single-threaded; \textsc{popqc} is the one tool here that parallelizes and
uses all eight cores, so the $10\times$ gap is against eight times the hardware.
The speedup holds at every circuit size and reaches $117\times$ on
\texttt{ground\_state\_estimation} ($0.12$ seconds against $14.4$).

\tool outperforms \textsc{popqc} on the majority of the benchmarks in terms of
gate reduction, usually with a significant gap. Every margin below is a median
of \emph{per-benchmark} differences, over the circuits both tools returned a
circuit for. We report margins in percentage points (pp): for example, if
\tool removes $40\%$ of a benchmark's gates and another tool removes $25\%$,
\tool's margin on that benchmark is $40\%-25\%=15$\,pp. By this measure,
\tool removes $18.4$\,pp more of the total gates
than \textsc{popqc} does, $28.9$\,pp more of the two-qubit gates, and $11.8$\,pp more of
the rotations. The margin widens on large circuits: over the $31$ Cobble block-encoding circuits it is $52.8$\,pp on
total gates.

Against \textsc{voqc} and Qiskit, \tool is one to four orders of magnitude faster.
Both time out on large benchmarks even with the three-hour limit---%
\textsc{voqc} on $30$ and Qiskit on $12$.
(\Cref{app:speedup-size} plots speedup against circuit size, where it
climbs with the input circuit size against every tool but \textsc{popqc}, whose gap stays flat.)
\tool also reduces more: $18.8$\,pp more of the total gates than
\textsc{voqc} at the median, and $32.8$\,pp more than Qiskit.

\paragraph{Rotation specialists}
Feynman times out on $52$ circuits and QuiZX on $26$, and both can be orders of magnitude slower than \tool on the circuits they do finish.

Non-Clifford rotations are the one metric on which either leads. Over the $83$ benchmarks
Feynman completes, it is $1.5$\,pp ahead of \tool at the median, and ahead
on $49$ of them against our $11$. QuiZX draws with \tool at the median over its
$105$: the tools tie on $77$, QuiZX leads on $27$, and \tool on one.

Both Feynman and QuiZX tend to increase total gate count. Over the $105$ circuits QuiZX completes, \tool is $44.7$\,pp ahead on total
gates and $62.9$\,pp on two-qubit gates. Feynman, over its $83$, is $40.2$\,pp behind \tool on total gates and
$3.6$\,pp behind on two-qubit gates.

\paragraph{Superoptimizers}
We time each superoptimizer to its best result rather than to exit; Wisq, for
example, reaches its best after a median of $64\%$ of its three-hour budget.

\Cref{fig:rq2-speedup-super} reports the results. \tool's median speedup over
Wisq is $122{,}959\times$, and it outperforms Wisq by $29.6$\,pp
on total gates at the median of the $130$ benchmarks Wisq returns a circuit
for, and by $27.0$\,pp on rotations---ahead on $110$ of them and behind on one.

That margin is almost entirely a matter of size: On the $58$ benchmarks between one and ten thousand gates, \tool's
lead narrows to $5.9$\,pp on total gates and $2.7$\,pp on two-qubit gates, where
Wisq is ahead on $24$ of the $58$. On the $72$ larger ones, Wisq effectively makes no gate reductions at all.

Quasar targets the \textsc{ibm} gate set, $\{\textsc{cx}, R_z, \textsc{sx}, X,
Z\}$, so we lower every benchmark into that basis and run \tool in the same
basis. Quasar receives $64$\,GB, twice the other tools: its setup assumes that
much, and at $32$\,GB it fails on most of the suite.

Even so, it optimizes only the smallest $40$ circuits and exhausts memory on the other $95$. Those $40$ cost
it $106.5$ hours of \textsc{cpu} time; \tool optimizes them in $9.8$ seconds.

On those $40$, \tool removes a median $4.8$\,pp more of the total
gates and $12.5$\,pp more of the rotations, ahead on $33$ and $29$ of them,
respectively, and behind on $7$ and none. Two-qubit gates are the exception:
the tools draw at the median, with \tool ahead on $19$ and Quasar on $15$.
 \Cref{app:quasar} compares against Quasar's published results on its own
suite of small circuits (median circuit size of $232$ gates).

\paragraph{Circuits with large reductions}
\tool reduces twenty-two benchmarks by more than $90\%$; we checked them all.
\texttt{ground\_state\_estimation} collapses from $390{,}180$ gates to $17$; we formally verified equivalence of the input and optimized circuits with \textsc{qcec}~\cite{burgholzer2021qcec}. The other
twenty-one are Cobble block-encoding circuits, and Cobble's own
paper~\cite{yuan2026cobble} reports the same redundancy, reachable there by
optimizing the high-level program instead. For the smaller ones, we simulated
the input and optimized circuits on a range of starting states and confirmed
that they agree.

\input{rq3-figures}

\subsection{RQ\ref{rq:incremental}: Speed and the Reductions}
\label{sec:rq-incremental}

\begin{takeaway}
Incrementality (\cref{sec:efficient}) makes \tool $10\times$ faster. Iterating to a fixpoint generates sizable gate reductions (9\,pp median, 48\,pp max). A larger \murm{} closely matches the reductions of a small \murm{} and is significantly slower.
\end{takeaway}

\paragraph{Incrementality}
We compare against \tool with the incremental mechanisms
(\cref{sec:efficient}) off, so each subcircuit is examined afresh and its
unitary built from scratch. The median slowdown is $10\times$; the whole-suite runtime rises
from $1.5$ to $18.9$ minutes ($12.3\times$).

Recall that the incrementality techniques apply within an iteration (incrementally constructing unitaries) and across iterations (maintaining a \emph{diff} of modified subcircuits).
Incrementality \emph{within} an
iteration is worth $7.8\times$ at the median on its own. Incrementality \emph{across}
iterations of the fixpoint---\emph{diffing}---is
worth $1.13\times$.

\paragraph{Fixpoints}
Compared with running \Cref{alg:linear-pass} iteratively to a fixpoint,
a single iteration of \Cref{alg:linear-pass} leaves gates behind on $114$ of the $135$ benchmarks; running to
convergence removes $9.6$\,pp more of the input at the median and
a maximum of $48.2$\,pp. The median benchmark
needs three iterations to converge, $21$ benchmarks need one iteration, and the most needs $16$.

\Cref{fig:rq3-fixpoints} summarizes this data for all benchmarks. 
At the median, the first iteration removes $74.8\%$ of the total gates that will be removed after a fixpoint is reached; the second iteration reaches $90\%$.

\paragraph{The size of the \murm{}}
We compare our configuration from RQ2---three qubits, $200{,}000$ entries per
qubit count, subcircuit size bound of $\ell=25$---against one raised on every axis: five qubits,
$5{,}000{,}000$ entries, $\ell=40$.

The larger map costs $16.2\times$ the optimization time at the median and
$5.2\times$ over the suite, counting optimization alone. It also takes up to
$1.3$\,s to load, which the default's map does not, so end-to-end the gap is
wider still: \cref{app:osuper} measures it whole-process and finds $41\times$ at the median. 
The two sizes of the \murm{} agree on all three metrics at once, to
within $0.5$\,pp, on $103$ benchmarks.
The improvements of the larger \murm{} are small, e.g., a median of $0.81$\,pp
and at most $1.31$\,pp on total gates, and a median of $1.16$\,pp on two-qubit gates.
In summary, \emph{a large \murm{} does not appear to be worth the runtime cost for this diverse suite.}

That comparison above moves all three bounds at once. \Cref{app:sweep} separates
them, sweeping every combination of qubit bound, entry cap, and subcircuit
bound---$1{,}260$ configurations over the same $135$ benchmarks.

%% file: rq1-figure.tex
\definecolor{rqn1}{RGB}{0,114,178}
\definecolor{rqn2}{RGB}{0,158,115}
\definecolor{rqn3}{RGB}{230,159,0}
\definecolor{rqn4}{RGB}{213,94,0}
\definecolor{rqn5}{RGB}{204,121,167}
\tikzset{
    rqn1/.style={color=rqn1, mark size=1.1pt, thick, mark options={fill=rqn1, draw=rqn1}},
    rqn2/.style={color=rqn2, mark size=1.1pt, thick, mark options={fill=rqn2, draw=rqn2}},
    rqn3/.style={color=rqn3, mark size=1.1pt, thick, mark options={fill=rqn3, draw=rqn3}},
    rqn4/.style={color=rqn4, mark size=1.1pt, thick, mark options={fill=rqn4, draw=rqn4}},
    rqn5/.style={color=rqn5, mark size=1.1pt, thick, mark options={fill=rqn5, draw=rqn5}},
}

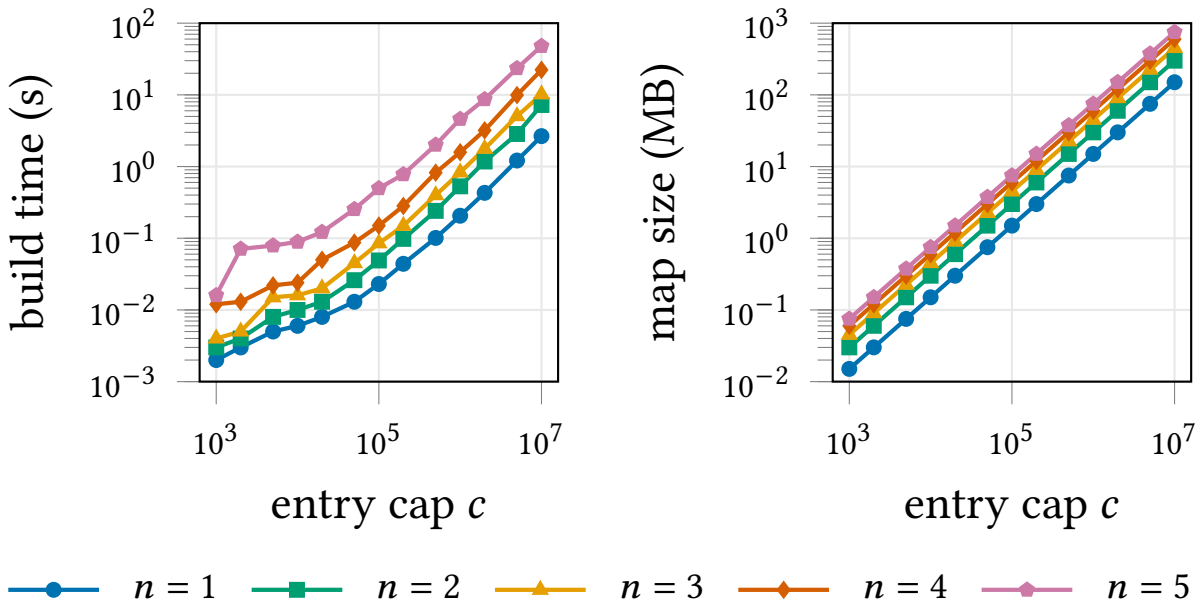
\begin{figure}[t]
    \centering
    \begin{tikzpicture}
        \begin{axis}[
        scale only axis, width=0.28\columnwidth,
        height=0.28\columnwidth,
        xlabel={entry cap $c$},
        xmode=log, ymode=log, xmin=625, xmax=16000000,
        xtick={1e3,1e5,1e7},
        grid=major, grid style={gray!18},
        tick align=outside, tick pos=left,
        legend style={font=\scriptsize, draw=none, cells={anchor=west},
                      inner sep=1pt, column sep=4pt},
        label style={font=\small}, tick label style={font=\tiny},
            ylabel={build time (s)},
            ymin=0.001, ymax=100,
            ytick={1e-3,1e-2,1e-1,1e0,1e1,1e2},
            legend columns=-1, legend to name=rq1legend,
        ]
        \addplot[rqn1, mark=*] coordinates {(1000,0.002) (2000,0.003) (5000,0.005) (10000,0.006) (20000,0.008) (50000,0.013) (100000,0.023) (200000,0.044) (500000,0.101) (1000000,0.206) (2000000,0.43) (5000000,1.213) (10000000,2.657)};
        \addlegendentry{$n=1$}
        \addplot[rqn2, mark=square*] coordinates {(1000,0.003) (2000,0.004) (5000,0.008) (10000,0.01) (20000,0.013) (50000,0.026) (100000,0.049) (200000,0.098) (500000,0.241) (1000000,0.53) (2000000,1.176) (5000000,2.847) (10000000,7.224)};
        \addlegendentry{$n=2$}
        \addplot[rqn3, mark=triangle*] coordinates {(1000,0.004) (2000,0.005) (5000,0.015) (10000,0.016) (20000,0.02) (50000,0.045) (100000,0.085) (200000,0.149) (500000,0.399) (1000000,0.829) (2000000,1.769) (5000000,5.049) (10000000,10.14)};
        \addlegendentry{$n=3$}
        \addplot[rqn4, mark=diamond*] coordinates {(1000,0.012) (2000,0.013) (5000,0.022) (10000,0.024) (20000,0.05) (50000,0.087) (100000,0.15) (200000,0.282) (500000,0.822) (1000000,1.585) (2000000,3.2) (5000000,9.923) (10000000,22.32)};
        \addlegendentry{$n=4$}
        \addplot[rqn5, mark=pentagon*] coordinates {(1000,0.016) (2000,0.071) (5000,0.079) (10000,0.089) (20000,0.122) (50000,0.254) (100000,0.497) (200000,0.778) (500000,2.007) (1000000,4.601) (2000000,8.665) (5000000,23.47) (10000000,47.89)};
        \addlegendentry{$n=5$}
        \end{axis}
    \end{tikzpicture}
    \hspace{0.01\columnwidth}
    \begin{tikzpicture}
        \begin{axis}[
        scale only axis, width=0.28\columnwidth,
        height=0.28\columnwidth,
        xlabel={entry cap $c$},
        xmode=log, ymode=log, xmin=625, xmax=16000000,
        xtick={1e3,1e5,1e7},
        grid=major, grid style={gray!18},
        tick align=outside, tick pos=left,
        legend style={font=\scriptsize, draw=none, cells={anchor=west},
                      inner sep=1pt, column sep=4pt},
        label style={font=\small}, tick label style={font=\tiny},
            ylabel={map size (MB)},
            ymin=0.01, ymax=1000,
            ytick={1e-2,1e-1,1e0,1e1,1e2,1e3},
        ]
        \addplot[rqn1, mark=*] coordinates {(1000,0.01506) (2000,0.03006) (5000,0.07506) (10000,0.1501) (20000,0.3001) (50000,0.7501) (100000,1.5) (200000,3) (500000,7.5) (1000000,15) (2000000,30) (5000000,75) (10000000,150)};
        \addplot[rqn2, mark=square*] coordinates {(1000,0.03007) (2000,0.06007) (5000,0.1501) (10000,0.3001) (20000,0.6001) (50000,1.5) (100000,3) (200000,6) (500000,15) (1000000,30) (2000000,60) (5000000,150) (10000000,300)};
        \addplot[rqn3, mark=triangle*] coordinates {(1000,0.04509) (2000,0.09009) (5000,0.2251) (10000,0.4501) (20000,0.9001) (50000,2.25) (100000,4.5) (200000,9) (500000,22.5) (1000000,45) (2000000,90) (5000000,225) (10000000,450)};
        \addplot[rqn4, mark=diamond*] coordinates {(1000,0.0601) (2000,0.1201) (5000,0.3001) (10000,0.6001) (20000,1.2) (50000,3) (100000,6) (200000,12) (500000,30) (1000000,60) (2000000,120) (5000000,300) (10000000,600)};
        \addplot[rqn5, mark=pentagon*] coordinates {(1000,0.07511) (2000,0.1501) (5000,0.3751) (10000,0.7501) (20000,1.5) (50000,3.75) (100000,7.5) (200000,15) (500000,37.5) (1000000,75) (2000000,150) (5000000,375) (10000000,750)};
        \end{axis}
    \end{tikzpicture}

    \vspace{1pt}
    \ref{rq1legend}
    \caption{Cost of \murm{} synthesis per entry cap $c$ and
    qubit bound $n$. \emph{Left}: build time. \emph{Right}: 
    size. (Log-log plots.)}
    \Description{Two log-log plots side by side, each with one curve per qubit
    bound from one to five. On the left, build time against entry
    cap; on the right, serialized map size against entry cap. Every curve in
    both panels rises linearly with the cap.}
    \label{fig:rq1-cost}
\end{figure}

%% file: rq2-figures.tex
\begin{figure*}[t]
    \centering
    \includegraphics[width=\textwidth]{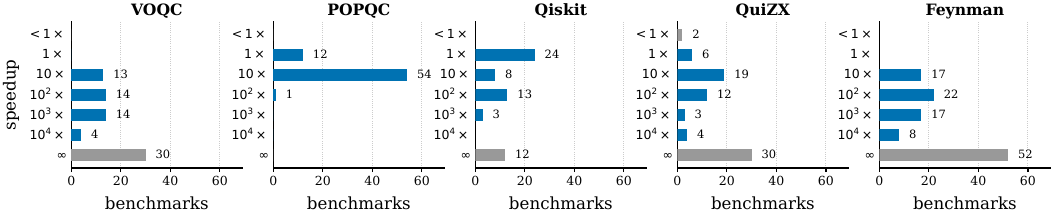}
    \caption{%
        \tool's speedup over each traditional optimizer, one panel per tool.
        A bar counts the benchmarks whose speedup falls in that
        order-of-magnitude band. The gray $<\!1\times$ bar counts the
        benchmarks the other tool wins, and $\infty$ those it returned no
        circuit for. Benchmarks on which both tools finish inside a second are omitted.%
    }
    \Description{For each traditional optimizer, a horizontal histogram of
    benchmarks per order-of-magnitude speedup band of this work over that
    tool.}
    \label{fig:rq2-speedup}
\end{figure*}

\begin{figure*}[t]
    \centering
    \includegraphics[width=\textwidth]{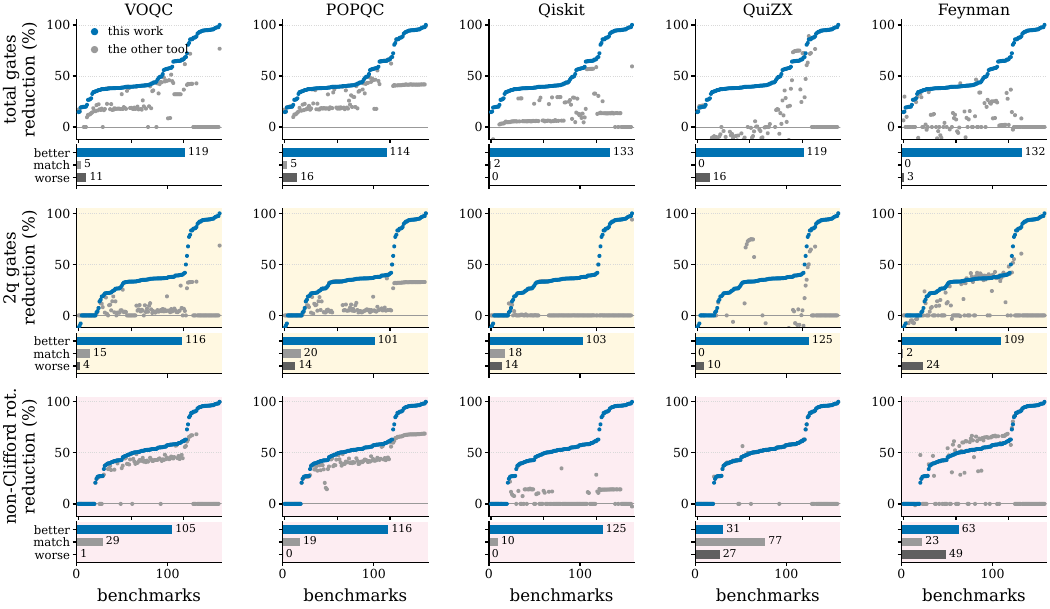}
    \caption{%
        Gate reduction against each traditional optimizer: one column per
        tool, one row per metric. Blue is \tool, gray the other tool, and each
        point is one benchmark. Benchmarks are ordered by \tool's reduction,
        so a blue point above a gray one is a benchmark where \tool removed
        more. The histogram below each plot counts the benchmarks on which
        \tool's reduction is better than, matches, or is worse than the other
        tool's.%
    }
    \Description{A grid of scatter plots comparing the per-benchmark gate
    reduction of this work against each traditional optimizer, for total
    gates, two-qubit gates, and non-Clifford rotations, each with a
    better/match/worse bar strip beneath it.}
    \label{fig:rq2-reduction}
\end{figure*}

\begin{figure}[t]
    \centering
    \includegraphics[width=\columnwidth]{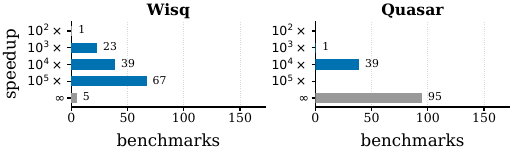}

    \vspace{0.6em}

    \includegraphics[width=\columnwidth]{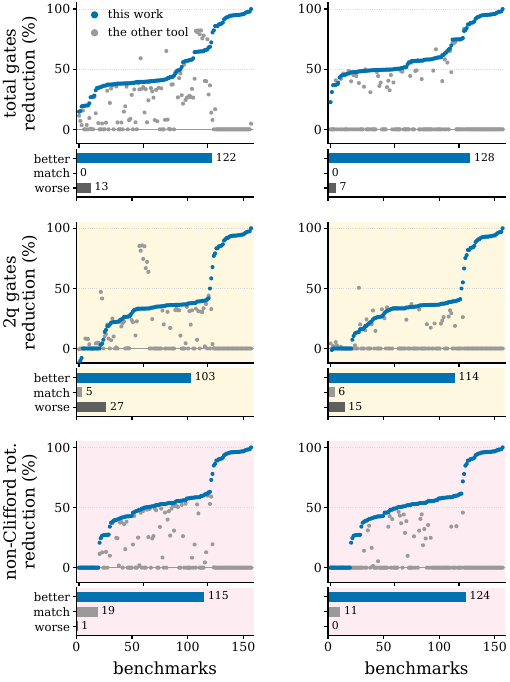}
    \caption{%
        \tool against the superoptimizers.
        \emph{Top}: speedup, binned by order
        of magnitude and timed to each tool's best result, with $\infty$
        counting the benchmarks that returned no circuit. \emph{Bottom}:
        reduction, drawn as in \cref{fig:rq2-reduction}.
        Quasar's column uses Quasar's basis on the circuits it was given;
        Wisq's uses the Clifford+$T$ suite.%
    }
    \Description{Two horizontal histograms of how many benchmarks fall in each
    order-of-magnitude speedup band for this work over Wisq and Quasar, and
    beneath them scatter plots comparing per-benchmark gate reduction against
    the same two tools, for total gates, two-qubit gates, and non-Clifford
    rotations.}
    \label{fig:rq2-speedup-super}
    \label{fig:rq2-super}
\end{figure}

%% file: rq3-figures.tex
\begin{figure}[t]
    \centering
    \includegraphics[width=\columnwidth]{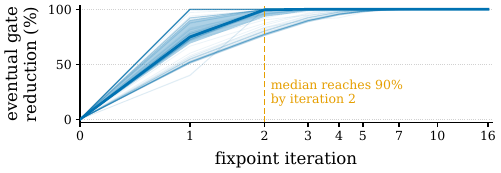}
    \caption{%
        Fraction of a benchmark's eventual gate reduction reached by each
        iteration. Faint: the $135$ benchmarks; solid: their pointwise median;
        band: the 25th--75th percentiles.%
    }
    \Description{A line plot of the fraction of the eventual gate reduction
    reached after each fixpoint iteration, for 135 benchmarks. The pointwise
    median rises to about 75 percent after one iteration and past 90 percent by
    the second, then flattens at 100 percent; the slowest benchmark takes 16
    iterations.}
    \label{fig:rq3-fixpoints}
\end{figure}

%% file: relatedwork.tex
\paragraph{Superoptimization}
We call our approach a superoptimizer because it synthesizes far more rewrites
than a handwritten optimizer can encode and matches or exceeds the reductions
of search-based superoptimizers (\cref{sec:rq-comparison}).

Unlike other quantum-circuit superoptimizers, we do not search rewrite orderings.
\textsc{queso} uses beam search~\cite{xu2023synthesizing}, Quartz cost-based backtracking~\cite{xu2022quartz}, \textsc{guoq} simulated annealing~\cite{xu2025optimizing}, Quasar equality saturation~\cite{yang2026quasar}, and QuaRL a learned rewrite policy~\cite{li2024quarl}.
(Classical superoptimization similarly searches for short instruction sequences, using exhaustive or synthesis-based techniques~\cite{massalin1987superoptimizer,granlund1992eliminating,sasnauskas2017souper}.)
Instead, we greedily scan the circuit to a fixpoint, trading optimality for speed.

Bansal and Aiken's assembly superoptimizer is perhaps the closest prior
work~\cite{bansal2006automatic}. Offline, it harvests x86 instruction windows,
enumerates cheaper candidates, and filters them with random-execution
fingerprints before \textsc{sat} validation; online, it canonicalizes each window and
queries the database. Like us, it pays for search once to make online
optimization a lookup. Later work likewise generates local optimizations or
instruction-selection rules from semantics~\cite{buchwald2015optgen,buchwald2018synthesizing,daly2024efficiently,noor2025misaal}. Its database maps canonicalized source patterns to replacements; a \murm{} instead maps each exact unitary modulo global phase to a minimal representative.

In reversible-circuit optimization, Shende et
al.~\cite{shende2003synthesis} enumerated optimal circuits for every three-bit
reversible function. Prasad et al.~\cite{prasad2006data} use such a library for
peephole optimization: they look up a subcircuit's permutation and replace it
with the stored minimum-cost circuit.
This is the most direct ancestor of the \murm{}. We generalize from classical
permutations to complex-valued unitaries, requiring exact cyclotomic arithmetic
and canonicalization modulo global phase. Because even a complete four-bit
reversible library is infeasible~\cite{prasad2006data}, our capped \murm{} is
optimal for its entries but incomplete.

\paragraph{Unitary synthesis}
\tool applies unitary synthesis~\cite{vatan2004optimal,shende2006synthesis,amy2013meet,giles2013exact,kliuchnikov2013fast,ross2016optimal,iten2016quantum}, as do \textsc{guoq} and BQSKit~\cite{xu2025optimizing,younis2022bqskit}. BQSKit numerically resynthesizes small-qubit blocks; \textsc{guoq} repeatedly resynthesizes during its online randomized search. Both procedures can take minutes~\cite{younis2022bqskit,xu2025optimizing}. A \murm{} instead provides an optimal but incomplete oracle built offline: a hit returns a minimum-gate circuit and a miss produces no rewrite, making lookup fast and predictable.

\paragraph{General optimization techniques}
Our approach could serve as an additional pass in Qiskit, t$|$ket$\rangle$, or staq~\cite{javadiabhari2024qiskit,sivarajah2020tket,amy2020staq}. Traditional compilers and specialized optimizers use fixed passes for cancellation, rotation merging, and algebraic or graphical simplification~\cite{amy2014polynomial,nam2018automated,hietala2021verified,kissinger2020reducing,duncan2020graph,kissinger2020pyzx,amy2025linear}.

\textsc{oac} and \textsc{popqc} pursue local optimality over bounded contiguous segments using an external oracle, whereas we supply an offline-synthesized \murm{} and inspect connected subcircuits in a linear scan~\cite{arora2025local,liu2025popqc}.

%% file: conclusion.tex
We have presented a fast and scalable approach for quantum-circuit superoptimization. The key underlying idea is the synthesis of a map from unitaries to minimal circuits implementing them. This map is then used as an oracle driving a fast, greedy optimization algorithm that runs to a fixpoint on a given input circuit.

We see many avenues for future exploration:
First, we would like to explore how to extend the \murm{} to continuous gate sets, e.g., with arbitrary Z-rotations. 
Second, it would be interesting to investigate the optimization gains from relaxing the greediness of the algorithm, e.g., by exploring many subcircuit orderings in parallel or via reinforcement learning. This would potentially allow us to eke out additional optimization gains at the cost of longer runtime.
Third, it would be interesting to ask whether our ideas can be ported to other representations of quantum circuits, e.g., Pauli-based computation, which has become a standard intermediate representation in the fault-tolerance literature.

%% file: appendix.tex
\Cref{alg:linear-pass} is stated abstractly over an ordered set $\mathsf{SubCirc}$ of
candidate subcircuits. This appendix defines the particular family used by our
implementation and shows how to construct its members on the fly. We call
these candidates \emph{anchored connected subcircuits}; they are one efficient
choice of $\mathsf{SubCirc}$, rather than the set of all connected subsets of the
circuit's dependency graph. We then state the pass together with the
incremental construction of \Cref{sec:efficient}, in the form we implement.

\paragraph{Dependencies.}
Two gates are \emph{dependent} when they act on a common qubit. Independent
gates act on disjoint qubits.

Fix a circuit $C = g_1;\dots;g_m$ and refer to its gates by their positions
$1,\dots,m$. Dependency is then a relation on positions: we write $i\bowtie j$
when the gates $g_i$ and $g_j$ are dependent. It is symmetric but not transitive,
since two gates can each share a qubit with a third and none with each other.

\paragraph{Anchored connected subcircuits.}
Every set of positions $S$ determines a \emph{subcircuit} $C|_S$: the circuit made
of the gates at those positions, in order.

\begin{definition}[Anchored connected subcircuit]
\label{def:connected-subcircuit}
For positions $a\leq b$, let $\bowtie_{a,b}$ be the restriction of $\bowtie$ to
the gates of $g_a;\dots;g_b$, and let $\bowtie_{a,b}^{*}$ be its reflexive
transitive closure. Put
\[
    \operatorname{comp}(a,b) =
    \{\, j : a \mathrel{\bowtie_{a,b}^{*}} j \,\}.
\]
An \emph{anchored connected subcircuit} of $C$ is one of the form
$C|_{\operatorname{comp}(a,b)}$ with $b\in\operatorname{comp}(a,b)$; the gate
$g_a$ is its \emph{anchor} and $g_b$ is its last gate.
\end{definition}

The restriction is taken before the closure. A gate outside $g_a;\dots;g_b$ never
links two members, even if it would link them elsewhere in the circuit.

\begin{example}
\label{ex:connected}
Take the three-gate circuit $C = X_0;\, H_1;\, T_1$, so $g_1 = X_0$,
$g_2 = H_1$, and $g_3 = T_1$. Only $g_2$ and $g_3$ are dependent, both acting on
qubit $1$, so the anchored connected subcircuits of $C$ are
\[
    X_0, \qquad H_1, \qquad T_1, \qquad H_1;\,T_1.
\]
The gate $X_0$ joins nothing, being dependent on neither of the others.

Replacing $g_2$ by a \textsc{cnot} gives
$C' = X_0;\,\operatorname{\textsc{cnot}}_{0,1};\,T_1$, whose middle gate is dependent on
both of the others. The closure now links $g_1$ to $g_3$ through it, so
$\operatorname{comp}(1,3)$ is all of $C'$---even though $X_0$ and $T_1$ share
no qubit.

In $C'' = X_0;\,H_2;\,\operatorname{\textsc{cnot}}_{0,1}$, on the other hand,
$\operatorname{comp}(1,3) = \{1,3\}$. The gate $H_2$ is dependent on neither of
the others, so the subcircuit $X_0;\,\operatorname{\textsc{cnot}}_{0,1}$ skips over it.
\end{example}

The last case is the general one: an anchored connected subcircuit need not occupy a
contiguous span. A gate it skips is dependent on no member---otherwise the
closure would have included it---so it commutes with all of them, and the
members can be brought together without changing what the circuit computes. An
anchored connected subcircuit can therefore be rewritten where it sits.

\paragraph{The pass in full.}
The scan keeps a set $A$ of live anchors, each carrying the positions $S_a$ of the
subcircuit it anchors, and a set $\mathcal R$ of selected rewrites. Each subcircuit
is considered as soon as it grows. We select a rewrite only when it is strictly
smaller and no earlier selection has claimed its positions, so selections never
overlap. One reconstruction pass at the end applies them all.

\begin{algorithm*}[t]
\caption{Linear-scan optimization with subcircuit construction}
\label{alg:full}
\begin{algorithmic}[1]
    \Require a circuit $C = g_1;\dots;g_m$, a \murm{} $M$, bounds $q$ and $\ell$
    \Ensure a circuit equivalent to $C$ with no more gates
    \State $A\gets\emptyset$;\quad $\mathcal R\gets\emptyset$
    \For{$b\gets 1$ \textbf{to} $m$}
        \ForAll{$a\in A$ with $i\bowtie b$ for some $i\in S_a$,
                in increasing order of $a$}
            \If{$g_b$ acts only on qubits that $C|_{S_a}$ already uses}
                \State $S_a\gets S_a\cup\{b\}$
            \Else
                \State $S_a\gets\operatorname{comp}(a,b)$
                  \Comment{$g_b$ bridges}
            \EndIf
            \If{$C|_{S_a}$ touches more than $q$ qubits or has more than $\ell$
                gates}
                \State $A\gets A\setminus\{a\}$
            \Else
                \State \Call{Consider}{$S_a$}
            \EndIf
        \EndFor
        \State $S_b\gets\{b\}$;\quad $A\gets A\cup\{b\}$;\quad
               \Call{Consider}{$S_b$}
    \EndFor
    \State \Return $C$ with $C|_S$ replaced by $W'$ for every
           $(S,W')\in\mathcal R$
    \Statex
    \Function{Consider}{$S$}
        \State $W\gets C|_S$;\quad $W'\gets M(\canon(\sem{W}))$
        \If{$W'$ is defined \textbf{and} $\lvert W'\rvert<\lvert W\rvert$
            \textbf{and} no position of $S$ is claimed}
            \State add $(S,W')$ to $\mathcal R$ and claim every position of $S$
        \EndIf
    \EndFunction
\end{algorithmic}
\end{algorithm*}

%% file: appendix-cyclotomic.tex
Canonicalization is the one step of \cref{sec:considerations} that cannot be
performed literally over the ring. This appendix gives the construction we use
instead.

\paragraph{Normal forms in the ring.}
Write $\omega = e^{i\pi/4}$ and let
\[
    R = \mathbb Z[\tfrac{1}{\sqrt 2},i]
      = \Big\{\,\frac{a + b\,\omega + c\,\omega^2 + d\,\omega^3}{\sqrt 2^{\,k}}
        \;\Big|\; a,b,c,d\in\mathbb Z,\; k\in\mathbb N \,\Big\}
\]
be the ring holding every amplitude of a Clifford+$T$
circuit~\cite{giles2013exact,kliuchnikov2013fast}. The representation
$(a,b,c,d,k)$ is not unique, since numerator and denominator can be scaled
together by $\sqrt 2$. We reduce $k$ as far as possible and store zero as $(0,0,0,0,0)$. Two ring
elements are then equal exactly when their reduced tuples agree.

\Cref{alg:ring-arith} gives the three operations. All of them are integer
arithmetic on five-tuples: no floating point appears anywhere, so equality is
exact.

\emph{Reduction} is what makes the representation unique.
Since $\sqrt 2 = \omega - \omega^3$, multiplying a numerator by $\sqrt 2$ is
the integer map $(a,b,c,d)\mapsto(b-d,\,a+c,\,b+d,\,c-a)$, and inverting it
shows a numerator is divisible by $\sqrt 2$ exactly when $a+c$ and $b+d$ are
both even. \Call{Reduce}{} divides out that factor for as long as it is
present, so no two tuples of the same value survive with different $k$.

\emph{Addition} needs a common denominator, so the element with the smaller
$k$ is scaled up by the same $\sqrt 2$ map until the two agree; the numerators
then add componentwise.

\emph{Multiplication} follows from $\omega^4=-1$, which folds the six degrees
of the product back into four. Multiplication by $\omega$ alone is the special
case $(a,b,c,d)\mapsto(-d,a,b,c)$: a cyclic shift with one sign flip, leaving
$k$ untouched. Canonicalization needs only that case.

\begin{algorithm*}[t]
\caption{Arithmetic in $R=\mathbb Z[\tfrac{1}{\sqrt 2},i]$, on tuples
$(a,b,c,d,k)$ denoting $(a+b\omega+c\omega^2+d\omega^3)/\sqrt 2^{\,k}$}
\label{alg:ring-arith}
\begin{algorithmic}[1]
    \Function{Reduce}{$a,b,c,d,k$}
        \If{$a=b=c=d=0$}
            \State \Return $(0,0,0,0,0)$
                \Comment{one representative for zero}
        \EndIf
        \While{$k>0$ \textbf{and} $a+c$ even \textbf{and} $b+d$ even}
            \State $(a,b,c,d,k)\gets
                    \big(\tfrac{b-d}{2},\ \tfrac{a+c}{2},\
                          \tfrac{b+d}{2},\ \tfrac{c-a}{2},\ k-1\big)$
        \EndWhile
        \State \Return $(a,b,c,d,k)$
    \EndFunction
    \Statex
    \Function{Add}{$(a_1,b_1,c_1,d_1,k_1)$, $(a_2,b_2,c_2,d_2,k_2)$}
        \While{$k_1<k_2$}
            \Comment{scale by $\sqrt 2$ until the denominators agree}
            \State $(a_1,b_1,c_1,d_1,k_1)\gets
                    (b_1-d_1,\ a_1+c_1,\ b_1+d_1,\ c_1-a_1,\ k_1+1)$
        \EndWhile
        \While{$k_2<k_1$}
            \State $(a_2,b_2,c_2,d_2,k_2)\gets
                    (b_2-d_2,\ a_2+c_2,\ b_2+d_2,\ c_2-a_2,\ k_2+1)$
        \EndWhile
        \State \Return \Call{Reduce}{$a_1{+}a_2,\ b_1{+}b_2,\ c_1{+}c_2,\
                                        d_1{+}d_2,\ k_1$}
    \EndFunction
    \Statex
    \Function{Mul}{$(a_1,b_1,c_1,d_1,k_1)$, $(a_2,b_2,c_2,d_2,k_2)$}
        \Comment{$\omega^4=-1$}
        \State $a \gets a_1a_2 - b_1d_2 - c_1c_2 - d_1b_2$
        \State $b \gets a_1b_2 + b_1a_2 - c_1d_2 - d_1c_2$
        \State $c \gets a_1c_2 + b_1b_2 + c_1a_2 - d_1d_2$
        \State $d \gets a_1d_2 + b_1c_2 + c_1b_2 + d_1a_2$
        \State \Return \Call{Reduce}{$a,b,c,d,k_1+k_2$}
    \EndFunction
\end{algorithmic}
\end{algorithm*}

\paragraph{Canonicalization over $R$.}
The only elements of
$R$ with modulus one are the eight powers of $\omega$, and those are exactly
the global phases relating two Clifford+$T$ unitaries. Canonicalization is therefore a choice among
eight candidates.

Order numerator tuples lexicographically in $(a,b,c,d)$, writing
$x\sqsubset y$ for the induced total order. The denominator plays no part:
multiplying by $\omega$ leaves $k$ untouched, so all eight candidates share
one, and canonicalization is a statement about numerators alone.
\Cref{alg:ring-canon} computes $\canon_R(U)$.

\begin{algorithm*}[t]
\caption{Canonicalization over $R$, up to global phase}
\label{alg:ring-canon}
\begin{algorithmic}[1]
    \Require a matrix $U$ over $R$, in reduced tuples, with $U\neq 0$
    \Ensure the unique representative of $\{\,\omega^{j}U : 0\leq j<8\,\}$
    \Function{CanonR}{$U$}
        \State $u \gets$ the first nonzero entry of $U$ in row-major order
            \Comment{any fixed order will do}
        \State $j^{*} \gets 0$;\quad $v \gets u$
        \For{$j \gets 1$ \textbf{to} $7$}
            \State $u \gets (-u_d,\ u_a,\ u_b,\ u_c,\ u_k)$
                \Comment{$u\gets\omega u$: shift, one sign flip, $k$ fixed}
            \If{$u \sqsubset v$}
                \State $v \gets u$;\quad $j^{*} \gets j$
            \EndIf
        \EndFor
        \State \Return $\omega^{\,j^{*}}U$
            \Comment{the same shift applied to every entry}
    \EndFunction
\end{algorithmic}
\end{algorithm*}

The entry $u$ is chosen by a rule that depends only on which entries are
nonzero, so two unitaries differing by a global phase select the same position.
The eight candidates are distinct because $u\neq0$, which makes $j^{*}$ unique.
Multiplying by $\omega$ never changes $k$, so no candidate needs reducing and
the comparison is a lexicographic test on four integers. The cost is eight
shifts of a single entry plus one pass over the matrix, and every intermediate
value stays in $R$.

\begin{theorem}[Ring canonicalization]
\label{thm:ring-canon}
Let $U$ and $V$ be the unitaries of two Clifford+$T$ circuits of equal
dimension. Then
\[
    \canon_R(U)=\canon_R(V)
    \quad\Longleftrightarrow\quad
    U=e^{i\theta}V\text{ for some }\theta\in\mathbb R.
\]
\end{theorem}

So $\canon_R$ decides the equality of \cref{lem:canon} without ever leaving the
ring, and we use it wherever \cref{sec:considerations} refers to $\canon$: when
fingerprinting a unitary and when confirming a candidate match.

%% file: rq1-figure-ibm.tex
\begin{figure}[t]
    \centering
    \begin{tikzpicture}
        \begin{axis}[
        scale only axis, width=0.28\columnwidth,
        height=0.28\columnwidth,
        xlabel={entry cap $c$},
        xmode=log, ymode=log, xmin=625, xmax=16000000,
        xtick={1e3,1e5,1e7},
        grid=major, grid style={gray!18},
        tick align=outside, tick pos=left,
        legend style={font=\scriptsize, draw=none, cells={anchor=west},
                      inner sep=1pt, column sep=4pt},
        label style={font=\small}, tick label style={font=\tiny},
            ylabel={build time (s)},
            ymin=0.001, ymax=100,
            ytick={1e-3,1e-2,1e-1,1e0,1e1,1e2},
            legend columns=-1, legend to name=rq1legendibm,
        ]
        \addplot[rqn1, mark=*] coordinates {(1000,0.003) (2000,0.003) (5000,0.004) (10000,0.006) (20000,0.009) (50000,0.014) (100000,0.023) (200000,0.042) (500000,0.108) (1000000,0.22) (2000000,0.527) (5000000,1.321) (10000000,2.876)};
        \addlegendentry{$n=1$}
        \addplot[rqn2, mark=square*] coordinates {(1000,0.003) (2000,0.004) (5000,0.008) (10000,0.01) (20000,0.016) (50000,0.028) (100000,0.051) (200000,0.094) (500000,0.244) (1000000,0.512) (2000000,1.04) (5000000,2.972) (10000000,6.831)};
        \addlegendentry{$n=2$}
        \addplot[rqn3, mark=triangle*] coordinates {(1000,0.005) (2000,0.005) (5000,0.016) (10000,0.017) (20000,0.023) (50000,0.05) (100000,0.084) (200000,0.158) (500000,0.436) (1000000,0.892) (2000000,1.834) (5000000,5.162) (10000000,11.28)};
        \addlegendentry{$n=3$}
        \addplot[rqn4, mark=diamond*] coordinates {(1000,0.014) (2000,0.015) (5000,0.025) (10000,0.028) (20000,0.057) (50000,0.101) (100000,0.168) (200000,0.341) (500000,0.908) (1000000,2.083) (2000000,4.113) (5000000,11.85) (10000000,24.42)};
        \addlegendentry{$n=4$}
        \addplot[rqn5, mark=pentagon*] coordinates {(1000,0.017) (2000,0.072) (5000,0.083) (10000,0.086) (20000,0.117) (50000,0.279) (100000,0.472) (200000,0.967) (500000,2.347) (1000000,5.284) (2000000,10.48) (5000000,33.1) (10000000,56.54)};
        \addlegendentry{$n=5$}
        \end{axis}
    \end{tikzpicture}
    \hspace{0.01\columnwidth}
    \begin{tikzpicture}
        \begin{axis}[
        scale only axis, width=0.28\columnwidth,
        height=0.28\columnwidth,
        xlabel={entry cap $c$},
        xmode=log, ymode=log, xmin=625, xmax=16000000,
        xtick={1e3,1e5,1e7},
        grid=major, grid style={gray!18},
        tick align=outside, tick pos=left,
        legend style={font=\scriptsize, draw=none, cells={anchor=west},
                      inner sep=1pt, column sep=4pt},
        label style={font=\small}, tick label style={font=\tiny},
            ylabel={map size (MB)},
            ymin=0.01, ymax=1000,
            ytick={1e-2,1e-1,1e0,1e1,1e2,1e3},
        ]
        \addplot[rqn1, mark=*] coordinates {(1000,0.01506) (2000,0.03006) (5000,0.07506) (10000,0.1501) (20000,0.3001) (50000,0.7501) (100000,1.5) (200000,3) (500000,7.5) (1000000,15) (2000000,30) (5000000,75) (10000000,150)};
        \addplot[rqn2, mark=square*] coordinates {(1000,0.03007) (2000,0.06007) (5000,0.1501) (10000,0.3001) (20000,0.6001) (50000,1.5) (100000,3) (200000,6) (500000,15) (1000000,30) (2000000,60) (5000000,150) (10000000,300)};
        \addplot[rqn3, mark=triangle*] coordinates {(1000,0.04509) (2000,0.09009) (5000,0.2251) (10000,0.4501) (20000,0.9001) (50000,2.25) (100000,4.5) (200000,9) (500000,22.5) (1000000,45) (2000000,90) (5000000,225) (10000000,450)};
        \addplot[rqn4, mark=diamond*] coordinates {(1000,0.0601) (2000,0.1201) (5000,0.3001) (10000,0.6001) (20000,1.2) (50000,3) (100000,6) (200000,12) (500000,30) (1000000,60) (2000000,120) (5000000,300) (10000000,600)};
        \addplot[rqn5, mark=pentagon*] coordinates {(1000,0.07511) (2000,0.1501) (5000,0.3751) (10000,0.7501) (20000,1.5) (50000,3.75) (100000,7.5) (200000,15) (500000,37.5) (1000000,75) (2000000,150) (5000000,375) (10000000,750)};
        \end{axis}
    \end{tikzpicture}

    \vspace{1pt}
    \ref{rq1legendibm}
    \caption{Cost of \murm{} synthesis over the \textsc{ibm} alphabet, in the
    layout of \cref{fig:rq1-cost}. \emph{Left}: build time. \emph{Right}:
    size. (Log-log plots.)}
    \Description{Two log-log plots side by side, each with one curve per qubit
    bound from one to five, for the \textsc{ibm} alphabet. On the left, build time against entry
    cap; on the right, serialized map size against entry cap. Every curve in
    both panels rises linearly with the cap, as in the Clifford+T figure.}
    \label{fig:rq1-cost-ibm}
\end{figure}
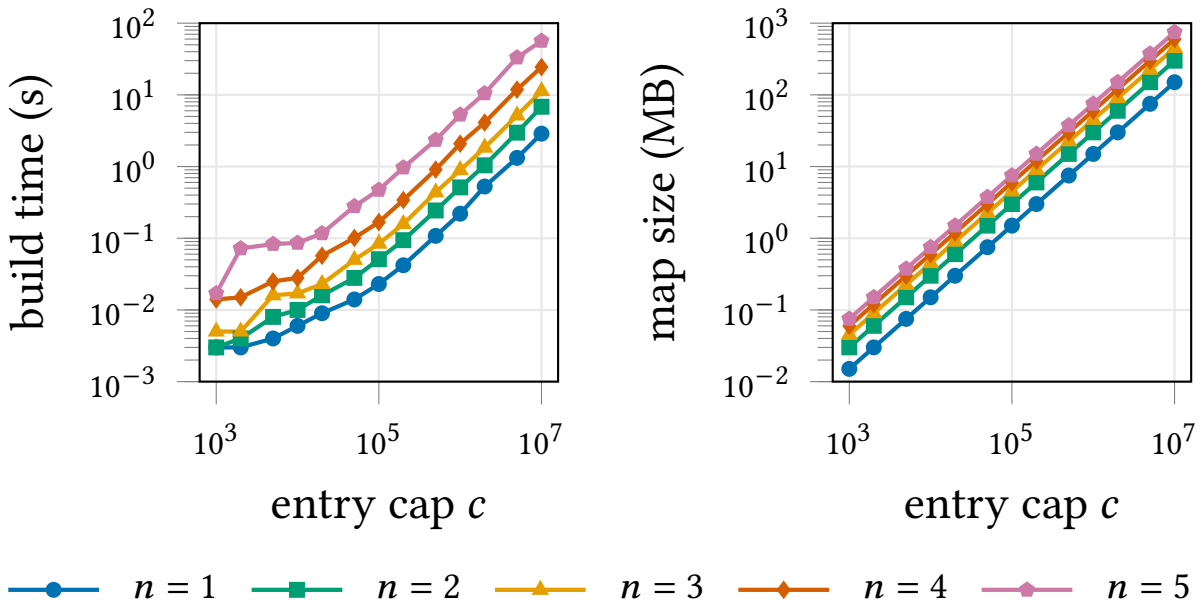

%% file: appendix-basis.tex
\Cref{sec:rq-synthesis} measures \murm{} synthesis over the fault-tolerant
alphabet $\{x, z, s, s^\dagger, t, t^\dagger, h, \textsc{cx}\}$. We synthesize a
\murm{} by enumerating circuits over a chosen alphabet, so differences in the
result may arise from the alphabet rather than the construction. We repeat the experiment exactly, changing only the gate
set, over the \textsc{ibm} alphabet $\{x, z, s, s^\dagger, t, t^\dagger,
\textsc{sx}, \textsc{cx}\}$---the basis of \cref{app:quasar}, which replaces
$h$ with $\textsc{sx}$ and leaves the rest alone. The same thirteen entry caps
at the same five qubit bounds, five cold builds each, one process per build.

\Cref{fig:rq1-cost-ibm} is the result, drawn in the layout of
\cref{fig:rq1-cost}. Both costs grow linearly in the cap at every qubit count,
as before. \Cref{tab:rq1-basis} puts the two alphabets side by side.

\begin{table}[t]
    \centering
    \caption{\murm{} synthesis over the two alphabets at the largest cap swept,
    $c=10^7$ per qubit count. \emph{Slope} is the log--log exponent of build
    time against $c$, fitted over caps of $50{,}000$ and up where startup no
    longer dominates; one is linear.}
    \label{tab:rq1-basis}
    \small
    \begin{tabular}{@{}c r r r r r@{}}
        \toprule
        & & \multicolumn{2}{c}{ns per entry} & \multicolumn{2}{c}{slope} \\
        \cmidrule(lr){3-4}\cmidrule(l){5-6}
        $n$ & entries & Clifford+$T$ & \textsc{ibm} & Clifford+$T$ & \textsc{ibm} \\
        \midrule
        $1$ & $10^7$ & $266$ & $288$ & $1.01$ & $1.03$ \\
        $2$ & $2\times10^7$ & $361$ & $342$ & $1.06$ & $1.04$ \\
        $3$ & $3\times10^7$ & $338$ & $376$ & $1.04$ & $1.04$ \\
        $4$ & $4\times10^7$ & $558$ & $610$ & $1.06$ & $1.06$ \\
        $5$ & $5\times10^7$ & $958$ & $1131$ & $1.00$ & $1.03$ \\
        \bottomrule
    \end{tabular}
\end{table}

%% file: appendix-rewrites.tex
\begin{figure}[t]
    \centering
    \includegraphics[width=\columnwidth]{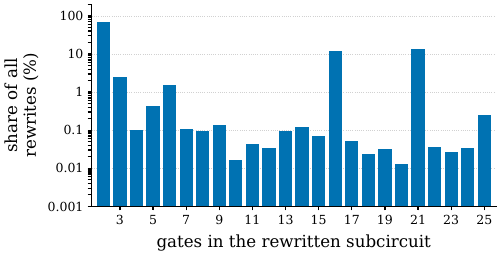}
    \caption{%
        Sizes of the subcircuits \tool{} rewrites, over the $12{,}310{,}782$
        rewrites the default configuration installs across the $135$ benchmarks
        of \cref{sec:rq-incremental}. One count per rewrite, so the largest
        circuits contribute the most counts, and the share axis is logarithmic.%
    }
    \Description{A bar histogram of the number of gates in each rewritten
    subcircuit, on a logarithmic share axis. Two-gate rewrites dominate at
    sixty-eight percent, and two isolated spikes sit at sixteen and
    twenty-one gates.}
    \label{fig:rq3-match-sizes}
\end{figure}

\Cref{fig:rq3-match-sizes} gives the size of every subcircuit the default
configuration replaced.

The $135$ benchmarks yield $12{,}310{,}782$ rewrites, and the distribution is
concentrated at the bottom. The median rewrite spans two gates, $68.5\%$ span exactly
two, and $73.1\%$ span six or fewer; a rewrite removes $5.0$ gates on average.

The rest of the mass sits in two spikes, at $16$ gates and at $21$.
These are primarily artifacts of Cobble benchmarks, which are generated via the same programmatic process.

%% file: appendix-osuper.tex
\begin{figure}[t]
    \centering
    \includegraphics[width=0.62\columnwidth]{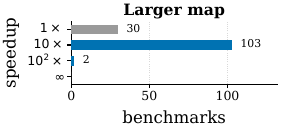}
    \caption{%
        Speedup of the default \murm{} over the larger one, binned by order of
        magnitude, drawn as \cref{fig:rq2-speedup-super}. Benchmarks on which
        both configurations finish inside a second are omitted as noise, so the bars
        total less than $135$.%
    }
    \Description{A horizontal histogram of how many benchmarks fall in each
    order-of-magnitude speedup band for the default map over the larger one.}
    \label{fig:rq3-osuper-speedup}
\end{figure}

\begin{figure}[t]
    \centering
    \includegraphics[width=0.62\columnwidth]{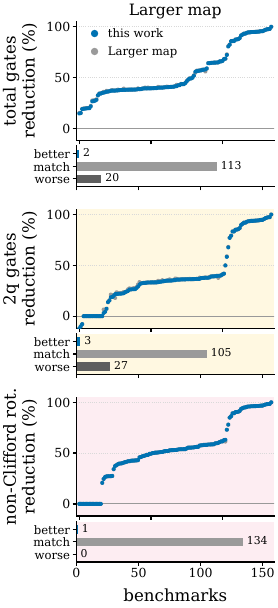}
    \caption{%
        Reduction of the default \murm{} against the larger one, drawn as
        \cref{fig:rq2-super} except that the strip counts a benchmark as a match
        when the two reductions agree to within $0.5$\,pp. The two series lie on
        top of each other on every metric, which is the result: the gray is
        hidden because the larger map returns almost the same circuit.%
    }
    \Description{Three scatter panels comparing the per-benchmark reduction of
    the default map against the larger one, for total gates, two-qubit gates,
    and non-Clifford rotations, each with a better/match/worse bar strip.}
    \label{fig:rq3-osuper-reduction}
\end{figure}

\Cref{sec:rq-incremental} reports that a larger \murm{}---five qubits,
$5{,}000{,}000$ entries, $\ell=40$---is a poor trade. Drawing it as \cref{sec:rq-comparison} draws the
superoptimizers shows that trade per benchmark.

The default is faster on every benchmark, with a median speedup of $41\times$: the
$<\!1\times$ band is empty, and the suite takes $210$ seconds against $1{,}345$.
These are whole-process times, measured as in \cref{sec:rq-comparison}, so each
invocation loads its own map: no benchmark finishes in under two seconds with
the larger map, against $34$\,ms with the default, and the tool reports up to
$1.3$\,s of that as map loading. The $16.2\times$ in \cref{sec:rq-incremental}
counts optimization alone, with the map loaded once for the whole suite; the two
figures differ by that fixed cost, which is itself part of what a larger map
buys you.
The larger map buys almost no additional reduction for that time.
\Cref{fig:rq3-osuper-reduction} shows the two series lying on top of one
another, and the counts bear that out. Counting a benchmark as a match when the
two reductions agree to within $0.5$\,pp, the configurations match on $113$ of
the $135$ benchmarks on total gates, on $105$ on two-qubit gates, and on $134$
of $135$ on non-Clifford rotations; $103$ agree on all three at once. Where they
differ the larger map usually leads---it wins $20$ benchmarks on total gates and
$27$ on two-qubit gates---but not uniformly: the default still wins $2$ and $3$.
In aggregate the gap all but disappears. Over the whole suite the larger map
removes $91.13\%$ of gates against the default's $91.07\%$, and $91.34\%$ of
two-qubit gates against $91.29\%$---differences of $0.06$ and $0.05$\,pp---with
the two indistinguishable on non-Clifford rotations. Its outputs are $0.7\%$
smaller in total, for $6.4\times$ the time. A wider window is not a superset of a narrower one, since
the scan claims gates greedily and one long window taken early can crowd out
two shorter ones that together removed more.

%% file: appendix-sweep.tex
\Cref{app:osuper} compares the default \murm{} with one larger configuration.
To isolate the effect of each bound and test alternatives to both
configurations, we sweep their full Cartesian product. The sweep uses qubit
bounds $n\in\{2,3,4,5\}$; entry caps from $10{,}000$ through $190{,}000$ in
increments of $20{,}000$, then from $200{,}000$ through $5{,}000{,}000$ in
increments of $200{,}000$; and window lengths
$\ell\in\{5,10,\ldots,45\}$. These $1{,}260$ configurations each run over the
$135$ benchmarks of \cref{sec:rq-comparison}, for $170{,}100$ optimizations.

\begin{table}[t]
    \centering
    \caption{Effect of changing bounds from the default \murm{} ($n=3$,
    $c=200{,}000$, $\ell=25$). Each cell reports
    \emph{wins}/\emph{draws}/\emph{losses} for the modified configuration
    against the default over $135$ benchmarks. A win or loss requires the gate
    reduction to differ by at least $0.5$ percentage points; smaller differences
    are draws.}
    \label{tab:sweep-ablation}
    \small
    \begin{tabular}{@{}l r r r@{}}
        \toprule
        & total gates & \shortstack{two-qubit\\gates}
                      & \shortstack{non-Clifford\\rotations} \\
        \midrule
        \multicolumn{4}{@{}l}{\emph{raising one bound}} \\
        qubits $\rightarrow 5$      & $0/135/0$  & $1/134/0$  & $0/135/0$ \\
        entries $\rightarrow 5{\times}10^6$ & $8/124/3$  & $15/116/4$ & $0/134/1$ \\
        window $\rightarrow 45$     & $0/135/0$  & $0/135/0$  & $0/135/0$ \\
        all three (\cref{app:osuper}) & $20/113/2$ & $27/105/3$ & $0/134/1$ \\
        \midrule
        \multicolumn{4}{@{}l}{\emph{lowering one bound}} \\
        qubits $\rightarrow 2$      & $1/91/43$  & $0/84/51$  & $0/98/37$ \\
        entries $\rightarrow 10{,}000$ & $1/119/15$ & $1/124/10$ & $0/132/3$ \\
        window $\rightarrow 10$     & $0/110/25$ & $0/125/10$ & $0/134/1$ \\
        all three                   & $1/81/53$  & $1/80/54$  & $0/98/37$ \\
        \bottomrule
    \end{tabular}
\end{table}

\Cref{tab:sweep-ablation} isolates one bound at a time and includes a joint
change for comparison. The full sweep supports three conclusions.

\paragraph{Increasing one bound rarely improves reduction.}
Raising the qubit bound from three to five improves only one benchmark, on
two-qubit gates. Raising the window length from $25$ to $45$ improves none.
Raising the entry cap to $5{\times}10^6$ has the largest individual effect,
improving total-gate reduction on $8$ benchmarks and two-qubit-gate reduction
on $15$. Raising all three bounds improves $20$ and $27$ benchmarks on those
metrics, respectively, which suggests that the bounds interact. None of these
changes improves the reduction of non-Clifford rotations on more than one
benchmark.

\paragraph{No swept configuration substantially improves on the default.}
The best configuration for total gates ($n=5$, $c=4.6{\times}10^6$,
$\ell=45$) wins on $21$ benchmarks, draws on $112$, and loses on $2$. The best
configuration for two-qubit gates ($n=5$, $c=5{\times}10^6$, $\ell=45$) wins
on $27$, draws on $105$, and loses on $3$. Across the entire grid, no
configuration improves the reduction of non-Clifford rotations on more than
one benchmark. Thus, increasing these bounds yields little additional reduction
on this benchmark suite.

\paragraph{The qubit bound matters most when reducing the configuration.}
Lowering only the entry cap to $10{,}000$ loses $15$ benchmarks on total gates;
lowering only the window length to $10$ loses $25$. In contrast, lowering the
qubit bound to two loses $43$ benchmarks on total gates, $51$ on two-qubit
gates, and $37$ on non-Clifford rotations. With all three reduced as shown in
\cref{tab:sweep-ablation}, the configuration still draws with the default on
$81$ benchmarks for total gates, $80$ for two-qubit gates, and $98$ for
non-Clifford rotations.

%% file: appendix-benchmarks.tex
\begin{figure}[t]
    \centering
    \includegraphics[width=0.82\columnwidth]{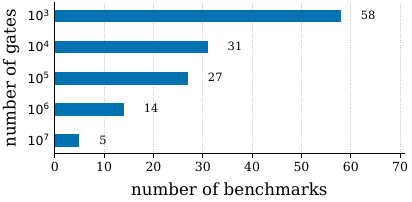}
    \caption{Benchmark sizes, one bar per order of magnitude.}
    \Description{A histogram of the 135 benchmark circuits binned by gate count
    in powers of ten, from a thousand gates to ten million.}
    \label{fig:benchmark-sizes}
\end{figure}

\Cref{fig:benchmark-sizes} gives the size distribution of the $135$ benchmarks
of \cref{sec:rq-comparison}. The suite spans four orders of magnitude, with
$46$ circuits past a hundred thousand gates and five past ten million.

%% file: appendix-speedup-size.tex
\begin{figure*}[t]
    \centering
    \includegraphics[width=\textwidth]{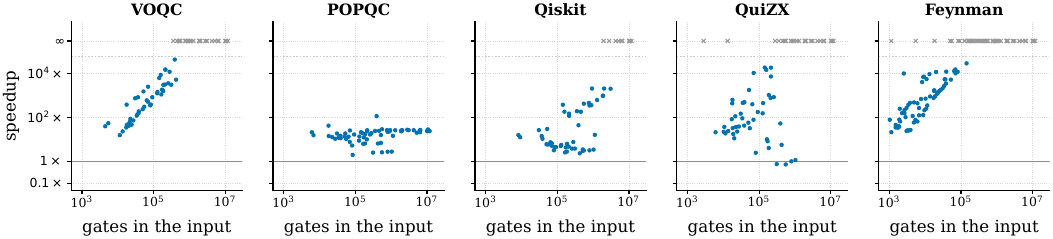}
    \caption{%
        \Cref{fig:rq2-speedup}'s speedups against the size of the input
        circuit. Runs that returned no circuit are drawn as crosses on the
        $\infty$ line. Benchmarks where both tools finish inside a second are
        omitted as noise.%
    }
    \Description{Five scatter plots on log axes, one per traditional
    optimizer, of speedup against input circuit size. The \textsc{voqc} and Feynman
    panels rise steeply from left to right, Qiskit rises gently, and \textsc{popqc} is
    flat.}
    \label{fig:rq2-speedup-size}
\end{figure*}

\Cref{fig:rq2-speedup-size} plots the speedups of \cref{fig:rq2-speedup}
against the size of the input circuit. The advantage grows with the circuit
against every tool but \textsc{popqc}. From the benchmarks under ten thousand
gates to those above a hundred thousand, the median speedup rises from
$48.0\times$ to $3{,}388\times$ over \textsc{voqc} and from $118\times$ to
$28{,}916\times$ over Feynman; Qiskit climbs more gently, $14.5\times$ to
$30.7\times$. \textsc{popqc} is nearly flat, $18.8\times$ against $23.8\times$, and
the one benchmark where it costs $117\times$ our time is a single outlier.

%% file: quasar-figures.tex
\begin{figure}[tp]
    \centering
    \includegraphics[width=0.72\columnwidth]{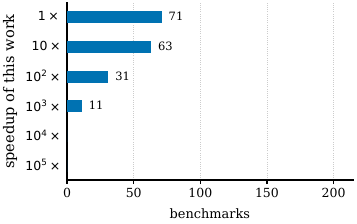}
    \caption{%
        Speedup of \tool over Quasar on Quasar's own $176$ benchmarks, binned
        by order of magnitude. Quasar's time is where its search stopped
        improving, from its published timelines; the $1\times$ row holds the
        benchmarks where it is faster, all of them small.%
    }
    \Description{A horizontal histogram showing how many of Quasar's 176
    benchmarks fall in each order-of-magnitude speedup band for this work over
    Quasar.}
    \label{fig:quasar-speedup}
\end{figure}

\begin{figure*}[tp]
    \centering
    \includegraphics[width=\textwidth]{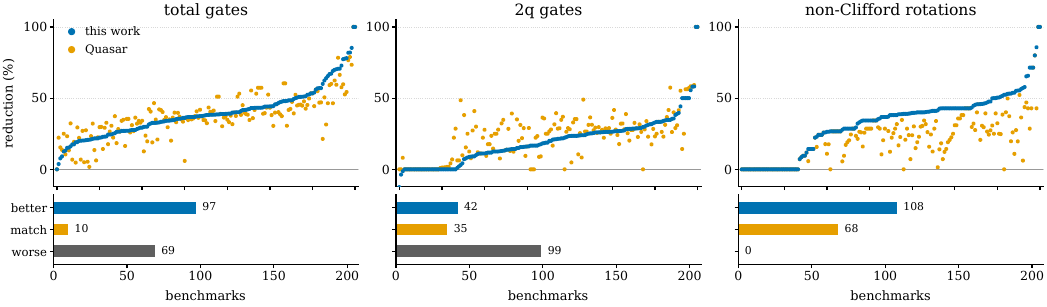}
    \caption{%
        Reduction on Quasar's own $176$ benchmarks, drawn as in
        \cref{fig:rq2-reduction}. \tool is run under \texttt{--ibm},
        so both tools are measured in Quasar's own basis.%
    }
    \Description{Three scatter panels, one per metric, comparing the
    per-benchmark reduction of this work against Quasar.}
    \label{fig:quasar-reduction}
\end{figure*}

%% file: appendix-quasar.tex
Here, we compare \tool against Quasar using the $176$ circuits in its evaluation
and its reported results.

\paragraph{Both maps.}
Quasar spends hours on a circuit, so we report \tool with both the small
\murm{} of \cref{sec:rq-comparison}---three qubits, $200{,}000$ entries,
$\ell=25$---and the large one of \cref{sec:rq-incremental}---five qubits,
$5{,}000{,}000$ entries, $\ell=40$. \Cref{tab:quasar-maps} gives both.
The figures draw the large map, which is the stronger of the two and still
finishes the suite in four minutes against Quasar's twelve hours.

\begin{table}[t]
    \centering
    \caption{\tool against Quasar on Quasar's own $176$ benchmarks, with each
    \murm{}. Reductions are medians; \emph{wins} counts benchmarks where \tool
    reduces more than Quasar at all.}
    \label{tab:quasar-maps}
    \small
    \begin{tabular}{@{}l r r r r r@{}}
        \toprule
        & \multicolumn{2}{c}{small \murm{}} & \multicolumn{2}{c}{large \murm{}}
          & Quasar \\
        \cmidrule(lr){2-3}\cmidrule(lr){4-5}\cmidrule(l){6-6}
        & red. & wins & red. & wins & red. \\
        \midrule
        total gates            & $37.1\%$ & $88$  & $38.0\%$ & $97$  & $37.0\%$ \\
        two-qubit gates        & $16.7\%$ & $35$  & $19.4\%$ & $42$  & $25.0\%$ \\
        non-Clifford rotations & $38.0\%$ & $108$ & $38.1\%$ & $108$ & $24.2\%$ \\
        \midrule
        suite time             & \multicolumn{2}{c}{$4.7$\,s}
                               & \multicolumn{2}{c}{$243$\,s}
                               & $12.2$\,h \\
        median speedup         & \multicolumn{2}{c}{$737\times$}
                               & \multicolumn{2}{c}{$15\times$} & \\
        \bottomrule
    \end{tabular}
\end{table}

The two maps differ least where \tool is strongest. On non-Clifford rotations
they are indistinguishable---$38.0\%$ against $38.1\%$, both ahead on the same
$108$ benchmarks---so that result costs nothing. The large map earns its place
on the other two metrics, nine more wins on total gates and seven on two-qubit
gates, and it is the only configuration whose two-qubit total comes in under
Quasar's: $15{,}934$ against $16{,}154$, where the small map gives $16{,}298$.
It costs $52\times$ the time to do it, which is why
\cref{sec:rq-incremental} keeps the small map for the main suite. Both maps beat Quasar's twelve hours by orders of magnitude.

\paragraph{Results.}
\Cref{fig:quasar-speedup,fig:quasar-reduction} show the per-benchmark shape of
the large map's row. The two tools are level on total gates. Quasar is the
better tool on two-qubit gates, which is the objective its search minimizes.
\tool is the better tool on the non-Clifford rotations that
dominate cost under fault tolerance, reducing them by a median of $38.1\%$ compared with Quasar's $24.2\%$, and
it is ahead there on $108$ of the $176$ benchmarks without losing one.

%% file: appendix-configs.tex
Every tool runs on the same cluster, pinned to a single \textsc{cpu} model so
the times are comparable. Each job takes one circuit, runs in the tool's own
container with eight cores and $32$~GB, and gets three hours. Quasar is
the exception at $64$~GB: its documentation assumes that figure and its runner
caps address space there. At half that, it fails on most of the suite. Only
\textsc{popqc} is parallel---\tool and the rest run single-threaded whatever
they are allocated. Output circuits are measured afterwards by a single
program, so no number here is a tool's own report.

Each tool runs in its strongest configuration for this task. Where a tool ships
a script that produced its published numbers, we run that script.

\paragraph{Qiskit 2.5.1.}
\texttt{transpile(circuit, basis\_gates=BASIS, optimization\_level=3,
seed\_transpiler=0)}, level~3 being its strongest preset, with the seed fixed
because level~3 uses randomized passes. 

\paragraph{\textsc{voqc}.}
Its default configuration.

\paragraph{\textsc{popqc}.}
The configuration shipped in its repository, with \texttt{n\_threads} following
the job's eight cores.

\paragraph{QuiZX.}
\texttt{quizx opt}, its default simplification.

\paragraph{Feynman.}
\texttt{feynopt -purecircuit -O3}. \texttt{-purecircuit} is required for
soundness: without it the tool assumes the input starts in $\ket{0}$.

\paragraph{Quasar.}
We run its own \texttt{scripts/run\_main.sh} configuration from the artifact
root.

\paragraph{Wisq.}
\texttt{--mode opt} for optimization only; \texttt{-resynth NONE} makes it rewrite-only, as this
comparison asks. We use total gate count as the optimization objective
(\texttt{--optimization\_\allowbreak objective} \texttt{TOTAL}).
\texttt{--opt\_timeout 10500} sits just under the job's three hours, so it
writes its result before the kill. The gate set is chosen per circuit to match the input, as its
documentation directs.